\documentclass[11pt]{article}
\usepackage[letterpaper,margin=1.0in]{geometry}
\usepackage{amsmath, amssymb, amsthm}
\usepackage{booktabs}
\usepackage{tabularx}
\usepackage{xcolor}
\usepackage{hyperref}
\usepackage{graphicx}
\usepackage{enumitem}
\usepackage[T1]{fontenc}
\usepackage[utf8]{inputenc}

\newtheorem{theorem}{Theorem}[section]
\newtheorem{lemma}[theorem]{Lemma}
\newtheorem{proposition}[theorem]{Proposition}
\newtheorem{corollary}[theorem]{Corollary}
\theoremstyle{definition}
\newtheorem{definition}[theorem]{Definition}

\theoremstyle{remark}
\newtheorem{remark}[theorem]{Remark}

\newcommand{\OPT}{\operatorname{OPT}}
\newcommand{\MST}{\operatorname{MST}}
\newcommand{\MSF}{\operatorname{MSF}}
\newcommand{\poly}{\operatorname{poly}}
\newcommand{\polylog}{\operatorname{polylog}}
\newcommand{\tO}{\widetilde{O}}

\newcommand{\eps}{\varepsilon}

\title{Sublinear Worst-Case Time and Subquadratic Space for Fully-Dynamic Steiner Tree on Graphs with Constant Recourse}

\author{
Bibek Maharjan, Sushant Bhattarai, Gokarna Sharma\\
\small Kent State University\\
\small\texttt{\{bmaharj1,sbhatt23,gsharma2\}@kent.edu}
\and
Sandeep S. Kulkarni\\
\small Michigan State University\\
\small\texttt{sandeep@msu.edu}}
\date{}

\begin{document}
\sloppy
\maketitle

\begin{abstract}
We present a unified, modular framework for maintaining an approximate Steiner tree on a weighted undirected graph $G = (V, E, w)$ under adaptive terminal insertions, terminal deletions, and bursty updates (insertions and deletions), achieving \emph{sublinear worst-case update time}, \emph{subquadratic or near-linear space}, and \emph{constant worst-case edge recourse} simultaneously, with \emph{zero dependence on the metric spread $D$}. Our bounds are parameterized modularly by the per-edge update time $t = t_{\mathrm{MSF}}$ of any comparison-based dynamic Minimum Spanning Forest (MSF) oracle: $t = \tO(1)$ for deterministic amortized~\cite{HdLT01} or randomized adaptive worst-case~\cite{MPGY26}, and $t = n^{o(1)}$ for strictly deterministic worst-case~\cite{CGLNPS20,NSW17}. Our framework strictly improves the graph-model state-of-the-art of Giliberti, Hajiaghayi, Mahdavi, and Yang~\cite{GHMY26} and {\L}\k{a}cki, O\'cwieja, Pilipczuk, Sankowski, and Zych~\cite{LOP15} across every graph family:
\begin{itemize}[leftmargin=1.5em]
    \item \textbf{Dense General Graphs (Improving~\cite{GHMY26}, Thm.~1.1):} We maintain a $(2+\eps)$-approximate Steiner tree in $\tO(t\sqrt{n}/\eps)$ \emph{worst-case} update time, $O(\eps^{-2}\ln(2/\eps))$ \emph{worst-case} edge recourse, and \emph{strict} $O(n^2)$ space (zero $\eps$-dependence in space). This de-amortizes~\cite{GHMY26}'s $\tO(\sqrt{n}/\eps)$ amortized time ($\Omega(n/\eps^2)$ worst-case), reduces recourse from $O(\sqrt{n}/\eps)$ amortized to $O_\eps(1)$ worst-case, and removes the $\eps$-dependence from space. For insertions-only, we obtain $(2+\eps)$ in $\tO(t\sqrt{n}/\eps)$ worst-case time with optimal $\lceil 1 + 12/\eps \rceil$ worst-case swaps.
    \item \textbf{Sparse General Graphs (Improving~\cite{GHMY26}, Thm.~1.2):} On sparse graphs ($m_G = \tO(n)$), we maintain a $(2+\eps)$-approximate tree for both mixed and insertions-only updates in $\tO_\eps(n^{1/2+\sigma})$ worst-case time, $O(\eps^{-2}\ln(2/\eps))$ worst-case recourse, and subquadratic space $\tO_\eps(n^{2 - 2\sigma/\lceil 2.01/\eps \rceil})$ ($0 < \sigma \le 1/4$). This improves~\cite{GHMY26}'s space-saving exponent $\sigma/\lceil 8/\eps\rceil$ by a factor of $\approx 7.9\times$ while upgrading amortized time and recourse to worst-case and constant worst-case, respectively.
    \item \textbf{Sub-$\sqrt{n}$ General Graphs (Dominating~\cite{LOP15}):} For any fixed integer $k \ge 2$, we maintain an exact $(4k-2)$-approximate tree (exact $6$ at $k=2$, exact $10$ at $k=3$) in $\tO_k(t n^{1/k})$ worst-case time and $\tO_k(t n^{1+1/k})$ space---strictly dominating~\cite{LOP15}'s randomized amortized $(6+\eps)$ in $\tO_\eps(\sqrt{n}\log D)$ and $(8k-4)$ in $\tO_k(n^{1/k}\log D)$ across ratio, determinism, worst-case guarantee, and spread independence---plus $(8k-4+\eps)$ with $O(\eps^{-1}\ln(2/\eps))$ worst-case recourse in the same sub-$\sqrt{n}$ time and space.
    \item \textbf{Planar, $H$-Minor-Free, and Bounded Doubling Dimension Graphs (Breaking $\sqrt{n}$ in Near-Linear Space):} On planar and $H$-minor-free graphs, we break the $\sqrt{n}$ barrier for $(2+\eps)$-approximation, achieving $\tO_{H,\eps}(t n^{1/3})$ worst-case update time and near-linear $\tO_{H,\eps}(tn)$ space (improving~\cite{LOP15}'s planar $\tO_\eps(\sqrt{n}\log D)$ amortized bound in exponent, determinism, worst-case guarantee, and spread independence). We also obtain $(2+\eps)$ with $O(\eps^{-2}\ln(2/\eps))$ worst-case recourse in $\tO_{H,\eps}(t\sqrt{n})$ worst-case time, and $(4+\eps)$ / $(8+\eps)$ (constant recourse) in $\polylog / n^{o(1)}$ time $\tO_{H,\eps}(t)$. On graphs of doubling dimension $d$, we achieve $(2+\eps)$ in near-linear $\tO(tnL)$ space ($L = (2/\eps)^{O(d)}$) with $\tO(tL/\eps)$ worst-case time for monotone updates.
    \item \textbf{Bursty Insertions, Deletions, and Mixed Bursts:} Via a new \emph{Exact Surrogate-Cut Lemma}, we bring every bursty insertion and bursty deletion regime into $\tO_k(t n^{1/k})$ worst-case time per update on general graphs (with sharpened factor $4k-2$) and $\polylog / n^{o(1)}$ time on planar/$H$-minor-free and doubling graphs. For large mixed bursts on dense graphs, a \emph{pooled-list dense batch rebuild} yields $(2+\eps)$ in $\tO(r + n^{1+o(1)}\eps^{-2})$ time and strict $O(n^2)$ space. We also prove an unconditional impossibility of strict metric-edge recourse $s \le b$ for mixed bursts (even with retained Steiner vertices), alongside $O(n\log n)$ $0$-swap free-pruning bounds.
    \item \textbf{Conditional and Structural Barriers:} We show that under the OMv conjecture~\cite{HKNS15}, no representative certificate with bottleneck stretch $< 3$ and explicit edge changes can beat $\sqrt{n}$ update time (and exact Steiner cost requires $\Omega(n^{1/2-o(1)})$ time), and that removing $n^{o(1)}$ deterministically from per-list-edit MSF maintenance is at least as hard as deterministic $\polylog$ worst-case dynamic connectivity.
\end{itemize}
\end{abstract}


\section{Introduction}
\label{sec:intro}

Maintaining a near-optimal Steiner tree under dynamic terminal updates (insertions and deletions) is a fundamental problem in dynamic graph algorithms and network design. Given an undirected, connected graph $G = (V, E, w)$ on $n = |V|$ vertices and $m_G = |E|$ positively weighted edges (inducing the shortest-path metric $d_G$), an online adaptive adversary maintains a live terminal set $A \subseteq V$ through terminal insertions, terminal deletions, or bursts of $r \le b$ updates. After each step, the algorithm must maintain a connected spanning tree $R$ of $A$ (representing shortest paths in $G$, optionally using non-terminal Steiner vertices in $V \setminus A$) whose weight $w(R)$ is competitive with the optimal Steiner tree weight $\OPT(A)$, while simultaneously minimizing three resources:
\begin{enumerate}[leftmargin=1.5em]
    \item \textbf{Update Computation Time:} the worst-case time required to update the internal data structures and output the edge changes to $R$;
    \item \textbf{Space Complexity:} the total memory used beyond (or including) the graph $G$, aiming for strict $O(n^2)$ space on dense graphs, subquadratic $o(n^2)$ space on sparse graphs ($m_G = \tO(n)$), and near-linear $\tO(n)$ space on structured graphs; and
    \item \textbf{Worst-Case Edge Recourse:} the number of edge additions and removals $|E(R_{\mathrm{old}}) \triangle E(R)|$ per update.
\end{enumerate}
Without access to an offline Steiner oracle, the classical minimum spanning tree (MST) heuristic~\cite{KMB81,TM80} sets a tight factor-$2$ competitive ceiling against $\OPT(A)$, making $(2+\eps)$-approximation the gold standard for dynamic terminal-based algorithms.

Historically, research on dynamic Steiner trees progressed along two complementary models:
\begin{itemize}[leftmargin=1.5em]
    \item \textbf{The Finite Metric-Space Model ($O(n^2)$ Space):} Initiated by Imase and Waxman~\cite{IW91} and advanced by Megow, Skutella, Verschae, and Wiese~\cite{MSVW12}, Gu, Gupta, and Kumar~\cite{GGK16}, and Gupta and Kumar~\cite{GK14}, this line of work focused on minimizing edge recourse in an abstract finite metric space $(V, d)$ with $O(1)$-time distance access. Recently, Maharjan, Bhattarai, Sharma, and Kulkarni~\cite{MBSK26} pushed all three recourse regimes---fully-dynamic, insertions-only (and bursts), and deletions-only (and bursts)---to the exact $(2+\eps)$ ceiling with deterministic worst-case recourse ($O(\eps^{-2}\ln(2/\eps))$ edits for fully-dynamic and $O(1/\eps)$ for monotone updates), and established both baseline polynomial-time and sublinear worst-case update-time implementations in the $O(n^2)$-space metric model, including monotone and bursty tradeoffs that were not studied in~\cite{GHMY26,LOP15}.
    \item \textbf{The Weighted-Graph Model (Sublinear Time \& Subquadratic Space):} {\L}\k{a}cki, O\'cwieja, Pilipczuk, Sankowski, and Zych~\cite{LOP15} (STOC 2015) pioneered sublinear-time dynamic Steiner trees on graphs, achieving randomized expected amortized $(6+\eps)$-approximation in $\tO_\eps(\sqrt{n}\log D)$ time and $(8k-4)$-approximation in $\tO_k(n^{1/k}\log D)$ time on general graphs, and $(2+\eps)$ in $\tO_\eps(\sqrt{n}\log D)$ amortized time on planar graphs---all depending on the logarithm of the metric spread $D = \frac{\max_{u \ne v} d_G(u,v)}{\min_{u \ne v} d_G(u,v)}$. Recently, Giliberti, Hajiaghayi, Mahdavi, and Yang~\cite{GHMY26} achieved a major breakthrough: a deterministic, spread-independent $(2+\eps)$-approximation on general graphs in $\tO(\sqrt{n}/\eps)$ \emph{amortized} update time ($O_\eps(n^2)$ space) on dense graphs, and $\tO_\eps(n^{1/2+\sigma})$ \emph{amortized} time with subquadratic space $\tO_\eps(n^{2 - \sigma/\lceil 8/\eps \rceil})$ on sparse graphs. However,~\cite{GHMY26} suffers $\Omega(n/\eps^2)$ worst-case time spikes, incurs $O(\sqrt{n}/\eps)$ amortized (and $\Theta(n)$ worst-case) recourse, carries an $\eps$-dependent $O_\eps(n^2)$ dense space blowup, does not break $\sqrt{n}$ on planar or minor-free graphs, and does not address monotone or bursty updates.
\end{itemize}

\noindent\textbf{This Paper.}
We resolve these graph-model bottlenecks across dense general graphs, sparse general graphs, sub-$\sqrt{n}$ general graphs, planar/$H$-minor-free graphs, graphs of bounded doubling dimension, and bursty graph updates. We show that \emph{worst-case} (WC) sublinear update time, \emph{strict $O(n^2)$ / subquadratic / near-linear} space, \emph{constant worst-case} edge recourse, \emph{zero dependence on metric spread $D$}, and \emph{resilience to an adaptive adversary} are all simultaneously achievable on weighted graphs. Crucially, our framework is completely modular in the plugged-in comparison-based dynamic Minimum Spanning Forest (MSF) oracle: letting $t = t_{\mathrm{MSF}}$ denote the per-edge MSF update time, plugging in Holm--de~Lichtenberg--Thorup~\cite{HdLT01} gives $t = \tO(1)$ deterministic amortized, Meierhans--Probst~Gutenberg--Yeh~\cite{MPGY26} gives $t = \tO(1)$ randomized adaptive worst-case, and Chuzhoy--Gao--Li--Nanongkai--Peng--Saranurak~\cite{CGLNPS20} (or Nanongkai--Saranurak--Wulff-Nilsen~\cite{NSW17}) gives $t = n^{o(1)}$ strictly deterministic worst-case.

\subsection{Our Contributions}
\label{sec:contributions}

Table~\ref{tab:baseline-comp} summarizes our direct improvements over the state-of-the-art graph-model baselines~\cite{GHMY26,LOP15}. Table~\ref{tab:single-master} lists our complete single-update bounds across all graph classes (the corresponding bursty-update table appears in Section~\ref{sec:bursty}).
\begin{table}[t]
\centering
\scriptsize
\renewcommand{\arraystretch}{1.18}
\begin{tabularx}{\textwidth}{@{}>{\raggedright\arraybackslash}p{0.18\textwidth} >{\raggedright\arraybackslash}p{0.26\textwidth} >{\raggedright\arraybackslash}p{0.28\textwidth} >{\raggedright\arraybackslash}X@{}}
\toprule
\textbf{Existing Graph Baseline} & \textbf{Existing Guarantee} & \textbf{Our Guarantee (Zero Spread $D$, Adaptive)} & \textbf{Direct Improvement} \\
\midrule
Giliberti et al.~\cite{GHMY26} (Dense, Thm.~1.1) &
$2+\eps$; $\tO(\sqrt{n}/\eps)$ amort.\ time ($\Omega(n/\eps^2)$ WC); $O(\sqrt{n}/\eps)$ amort.\ recourse; $O_\eps(n^2)$ space &
$2+\eps$; $\tO(t\sqrt{n}/\eps)$ WC time; $O(\eps^{-2}\ln(2/\eps))$ WC recourse; strict $O(n^2)$ space &
Amort.\ $\to$ WC time ($\sim\sqrt{n}$ WC speedup), $\sqrt{n} \to O_\eps(1)$ WC recourse, $\eps$-free $O(n^2)$ space \\
\addlinespace
Giliberti et al.~\cite{GHMY26} (Sparse, Thm.~1.2, $m_G = \tO(n)$) &
$2+\eps$; $\tO_\eps(n^{1/2+\sigma})$ amort.\ time \& recourse; space $\tO_\eps(n^{2-\sigma/\lceil 8/\eps \rceil})$ &
$2+\eps$; $\tO_\eps(n^{1/2+\sigma})$ WC time; $O(\eps^{-2}\ln(2/\eps))$ WC recourse; space $\tO_\eps(n^{2-2\sigma/\lceil 2.01/\eps \rceil})$ &
Amort.\ $\to$ WC time, $\approx 7.9\times$ better space-saving exponent, constant WC recourse \\
\addlinespace
{\L}\k{a}cki et al.~\cite{LOP15} (STOC '15, Planar) &
$2+\eps$; $\tO_\eps(\sqrt{n}\log D)$ amort.\ time; depends on $\log D$ &
$2+\eps$ in $\tO_{H,\eps}(t n^{1/3})$ WC time \& $\tO_{H,\eps}(tn)$ space; $4+\eps$ / $8+\eps$ in $\tO_{H,\eps}(t)$ ($\polylog / n^{o(1)}$) time &
Breaks $\sqrt{n}$ to $n^{1/3}$ WC for $2+\eps$; exponential speedup for $4+\eps$; zero $\log D$ \\
\addlinespace
{\L}\k{a}cki et al.~\cite{LOP15} (STOC '15, General) &
Rand.\ exp.\ amort.: $6+\eps$ in $\tO_\eps(\sqrt{n}\log D)$; $8k-4$ in $\tO_k(n^{1/k}\log D)$ &
Exact $6$ in $\tO(t\sqrt{n})$ \& $\tO(tn^{3/2})$ space; exact $4k-2$ ($10$ at $k=3$) in $\tO_k(tn^{1/k})$ \& $\tO_k(tn^{1+1/k})$ space &
Strictly dominates in ratio, determinism, WC time, zero $\eps$, and zero $\log D$ \\
\bottomrule
\end{tabularx}
\caption{Baseline-by-baseline comparison against the state-of-the-art graph-model algorithms. Throughout, $t = t_{\mathrm{MSF}}$ denotes the per-edge time of the plugged-in dynamic MSF oracle ($t = \tO(1)$ deterministic amortized~\cite{HdLT01} or randomized adaptive worst-case~\cite{MPGY26}; $t = n^{o(1)}$ deterministic worst-case~\cite{CGLNPS20,NSW17}). WC denotes worst-case}
\label{tab:baseline-comp}
\end{table}
\begin{table}[t]
\centering
\scriptsize
\renewcommand{\arraystretch}{1.18}
\begin{tabularx}{\textwidth}{@{}>{\raggedright\arraybackslash}p{0.23\textwidth} >{\raggedright\arraybackslash}p{0.13\textwidth} >{\raggedright\arraybackslash}p{0.26\textwidth} >{\raggedright\arraybackslash}p{0.15\textwidth} >{\raggedright\arraybackslash}X@{}}
\toprule
\textbf{Graph Class / Regime} & \textbf{Approx.} & \textbf{WC Update Time ($\tO$)} & \textbf{Space} & \textbf{WC Recourse} \\
\midrule
Dense Mixed (De-amortized~\cite{GHMY26}) & $2+\eps$ & $F_d = ta\sqrt{n} + E$ & strict $O(n^2)$ & $\tO(a\sqrt{n})$ \\
Dense Mixed (Const.\ Rec.) & $2+\eps$ & $F_d = ta\sqrt{n} + E$ & strict $O(n^2)$ & $O(s_2)$ edits \\
Dense Insertions-Only & $2+\eps$ & $F_d = ta\sqrt{n} + E$ & strict $O(n^2)$ & $\lceil 1 + 12a \rceil$ swaps \\
Dense Extension Lock & $4+\eps$ & $F_d = ta\sqrt{n} + E$ & strict $O(n^2)$ & $O(s_1)$ edits \\
\addlinespace
Sparse Mixed / Ins.\ ($m_G = \tO(n)$) & $2+\eps$ & $F_s(B_2) = (4^{B_2}+t)aX$ & $\tO(Z(B_2))$ & $O(s_2)$ / $\lceil 1+12a\rceil$ swaps \\
Sparse Extension Lock & $4+\eps$ & $F_s(B_4) = (4^{B_4}+t)aX$ & $\tO(Z(B_4))$ & $O(s_1)$ edits \\
\addlinespace
General Sub-$\sqrt{n}$ (Direct / Lock) & $4k-2$ / $8k-4+\eps$ & $tN$ / $ts_1 N$ & $\tO_k(tnN)$ & $\tO_k(N)$ / $O(s_1)$ \\
\addlinespace
$H$-Minor-Free / Planar (Sub-$\sqrt{n}$) & $2+\eps$ & $t n^{1/3}$ (fixed $\eps$) & $\tO_{H,\eps}(tn)$ & $\tO_{H,\eps}(n^{1/3})$ \\
$H$-Minor-Free / Planar (Const.\ Rec.) & $2+\eps$ & $tP(\sqrt{nP/u} + s_2 + \sqrt{n s_2})$ & $\tO(tnP)$ & $O(s_2)$ edits \\
$H$-Minor-Free / Planar (Portal Lock) & $4+\eps$ / $8+\eps$ & $tP$ / $tP s_1$ & $\tO(tnP)$ & $O(P)$ / $O(s_1)$ \\
\addlinespace
Doubling Dim.\ $d$ (Ins.\ / Del.\ Only) & $2+\eps$ & $tLa$ / $tL + a(t+a)$ & $\tO(tnL)$ & $O(a)$ edits \\
Doubling Dim.\ $d$ (Mixed) & $2+\eps$ & $L(ts_2 + \sqrt{n s_2})$ WC / $tLs_2$ amort. & $\tO(tnL)$ & $O(s_2)$ edits \\
\bottomrule
\end{tabularx}
\caption{Complete single-update table across all graph classes (zero spread $D$, adaptive adversary). Notation: $a = 1/\eps > 1$, $u = \eps/10^5$, $s_1 = a\ln(2a)$, $s_2 = a^2\ln(2a)$, $N = n^{1/k}$ (fixed $k \ge 2$), $X = n^{1/2+\sigma}$ ($0 < \sigma \le 1/4$), $B_2 = \lceil 2.01a \rceil$, $B_4 = 2\lceil 4.1a \rceil$, $Z(B) = n^{2-2\sigma/B}$, $P = O_H(a\log^2 n)$, $L = (2a)^{O(d)}$, and $E = ng^2 \cdot \mathbf{1}_{\{1/u \ge \sqrt{n}/g^2\}}$ ($g = t\log^{O(1)} n$, absorbed whenever $t = \tO(1)$).}
\label{tab:single-master}
\end{table}
In detail, our contributions span five interconnected fronts:
\begin{enumerate}[leftmargin=1.5em]
    \item \textbf{De-Amortizing Giliberti et al.\ and Achieving Constant WC Recourse on Dense Graphs (Section~\ref{sec:dense}):} We first resolve the main open problem of~\cite{GHMY26} by de-amortizing their two-level certificate $H = J_A \cup K_S$ using four rotating dynamic forests and a \emph{periodic MSF space-rebuilding} schedule, obtaining $(2+\eps)$-approximation in $\tO(t\sqrt{n}/\eps)$ worst-case time and strict $O(n^2)$ space. We then synthesize this sublinear certificate with the subdivision-and-redirection framework of~\cite{MBSK26}---without blowing up update time in $\eps$---achieving $(2+\eps)$, $O(\eps^{-2}\ln(2/\eps))$ worst-case recourse, strict $O(n^2)$ space, and the exact same $\tO(t\sqrt{n}/\eps)$ worst-case update time. For insertions-only updates, we eliminate deletion-collapse blocks and obtain $(2+\eps)$ in $\tO(t\sqrt{n}/\eps)$ worst-case time with $\lceil 1 + 12/\eps\rceil$ worst-case swaps.
    \item \textbf{Breaking $O(n^2)$ Space on Sparse and Sub-$\sqrt{n}$ General Graphs (Section~\ref{sec:sparse}):} On sparse graphs ($m_G = \tO(n)$), we combine a zero-weight degree-$3$ vertex reduction with a $B$-round bidirectional distance oracle and scaled-tail correction to improve~\cite{GHMY26}'s space exponent from $2 - \sigma/\lceil 8/\eps\rceil$ to $2 - 2\sigma/\lceil 2.01/\eps\rceil$ ($\approx 7.9\times$ larger saving), while achieving worst-case update time $\tO_\eps(n^{1/2+\sigma})$ and constant worst-case recourse. In the sub-$\sqrt{n}$ regime, direct-to-$\OPT$ charging on $k$-level radial lists yields exact $(4k-2)$-approximation in $\tO_k(t n^{1/k})$ worst-case time and $\tO_k(t n^{1+1/k})$ space (strictly dominating~\cite{LOP15}), and pairing it with Extension Lock yields $(8k-4+\eps)$ with $O(\eps^{-1}\ln(2/\eps))$ worst-case recourse.
    \item \textbf{Breaking $\sqrt{n}$ on Planar / $H$-Minor-Free Graphs and Near-Linear Space on Doubling Graphs (Section~\ref{sec:structured}):} Using deterministic minor-free portal covers~\cite{BFN19}, we compress space to near-linear $\tO_{H,\eps}(tn)$ and construct a two-level representative-star epoch hierarchy that achieves $(2+\eps)$ in $\tO_{H,\eps}(t n^{1/3})$ worst-case update time---breaking the $\sqrt{n}$ barrier of~\cite{LOP15} with zero $\log D$ dependence. We also obtain $(2+\eps)$ with $O(\eps^{-2}\ln(2/\eps))$ worst-case recourse in $\tO_{H,\eps}(t\sqrt{n})$ worst-case time, and $(4+\eps)$ / $(8+\eps)$ (constant recourse) in $\polylog / n^{o(1)}$ time $\tO_{H,\eps}(t)$. On graphs of doubling dimension $d$, deterministic polynomial-time $(1+\eps/8)$-ultrametric covers~\cite{FL22} yield $(2+\eps)$ in $\tO(tnL)$ space ($L = (2/\eps)^{O(d)}$) with $\tO(tL/\eps)$ worst-case time for insertions-only and $\tO(tL + \eps^{-1}(t+\eps^{-1}))$ for deletions-only.
    \item \textbf{Sublinear Bursty Insertions, Bursty Deletions, and Mixed Bursts (Section~\ref{sec:bursty}):} We resolve an explicit obstruction showing that $H = J_A \cup K_S$ does not preserve exact metric cut minima for deletions, and bypass it via the \emph{Exact Surrogate-Cut Lemma}. This brings all bursty deletion regimes (single-burst, repeated $5s < 9b$ vs.\ $5s \ge 9b$, $2$-swap, and penalized deletions) and bursty insertion regimes (delayed and immediate) into $\tO_k(tn^{1/k})$ worst-case time per update on general graphs (with sharpened factor $4k-2$) and $\polylog / n^{o(1)}$ time on minor-free and doubling graphs. For large mixed bursts on dense graphs, our \emph{pooled-list dense batch rebuild} achieves $(2+\eps)$ in $\tO(r + n^{1+o(1)}\eps^{-2})$ time and strict $O(n^2)$ space. We also prove an unconditional impossibility of strict metric-edge recourse $s \le b$ for mixed bursts (even with retained Steiner vertices), and give $O(n\log n)$ $0$-swap and spread-independent $1 \le s < b$ swap bounds under free dead-subtree pruning.
    \item \textbf{Fine-Grained and Structural Barriers (Section~\ref{sec:barriers}):} We prove conditional and unconditional barriers explaining the tightness of our exponents and constants: an OMv lower bound~\cite{HKNS15} ruling out $O(n^{1/2-c})$ update time for any $<3$-stretch representative certificate (and for exact Steiner cost), a reduction showing deterministic $\polylog$ worst-case per-list-edit MSF maintenance implies deterministic $\polylog$ worst-case dynamic connectivity, and exact sharpness constructions for $4k-2$, $4+2\rho$, $\Omega(b/(s+1))$ deletion bursts, and $\Omega(n)$ $0$-swap free pruning.
\end{enumerate}

\subsection{Overview of Challenges and Techniques}
\label{sec:tech-overview}

Combining sublinear worst-case graph algorithms with constant worst-case recourse and subquadratic space exposes six technical obstacles that cannot be solved by black-box composition of~\cite{GHMY26} and~\cite{MBSK26}:

\begin{itemize}[leftmargin=1.5em]
    \item \textbf{Challenge 1: De-Amortization and Unconditional Strict $O(n^2)$ Space.}
    In~\cite{GHMY26}, the sparse certificate $H = J_A \cup K_S$ periodically rebuilds its landmark sample $S$ when too many terminals have been deleted, causing $\Omega(n/\eps^2)$ worst-case spikes; moreover, deterministic worst-case MSF structures~\cite{CGLNPS20,NSW17} can accumulate space proportional to the total number of edge updates over time rather than the current graph size. We eliminate both bottlenecks via a \emph{four-forest rotating epoch schedule} (spreading rebuild work over $\Theta(\sqrt{n})$ updates with a widened deletion trim) paired with \emph{Periodic MSF Space-Rebuilding} (Lemma~\ref{lem:periodic-msf-space}), which rotates an empty-start MSF instance every $r$ elementary edits to cap MSF space at $\tO(tr)$ unconditionally. When $1/\eps$ is large relative to $\sqrt{n}/g^2$, a block-pair Kruskal sparsifier keeps total MSF edges below $O(n^2/g^2)$, guaranteeing strict $O(n^2)$ space with zero $\eps$-dependence.

    \item \textbf{Challenge 2: Merging Sublinear Certificates with Constant Recourse Without $\eps$-Blowup.}
    Naively running~\cite{MBSK26}'s Algorithm~1 on the sparse certificate $H = J_A \cup K_S$ fails in three ways: (i) deleting terminals alters $J_A$ across scales, breaking~\cite{MBSK26}'s static-metric Lemma~3.3; (ii) finding a maximum-score redirection over $s_2 = O(\eps^{-2}\ln(2/\eps))$ slots scans the tree in $\Omega(n)$ time per slot; and (iii) attaching a newly inserted terminal to the nearest active vertex in $T$ while performing $O(s_2)$ subdivision splices per update creates an $\Omega(\sqrt{n}\,s_2)$ bottleneck. We overcome all three via:
    \begin{enumerate}[label=(\alph*),leftmargin=1.5em]
        \item \emph{Joint Integral Repair:} Switching distance offsets at the unique threshold where both $x > K'\tau$ and $L_x \le p_G$ keeps the offset function $c_v(x)$ monotone nonincreasing across the entire range $[0,\infty)$, recovering the $(2+\eps)$ integral bound without ever comparing list graphs across deletions.
        \item \emph{Local Redirection Lemma:} Maintaining compressed token counts ($\deg - 2$ for dead vertices, $k$ for live vertices) and normalized residual-travel buckets in a balanced top-tree finds a globally valid redirection witness in $\tO(\log(1/\eps))$ worst-case time per slot.
        \item \emph{Asymmetric Euler-Tour Birth Index:} Storing landmark argmin arrays of size $p_{\mathrm{birth}} = \tO(n/K_{\mathrm{birth}})$ on a balanced sequence tree with one permanent leaf per vertex and setting $K_{\mathrm{birth}} = \lceil\sqrt{n s_2}\rceil$ balances the single birth scan ($\tO(K_{\mathrm{birth}})$) against $O(s_2)$ splices ($\tO(s_2 p_{\mathrm{birth}})$) at $\tO(\sqrt{n s_2}) = \tO(\sqrt{n}\,\eps^{-1}\sqrt{\ln(2/\eps)})$, fitting inside $\tO(t\sqrt{n}/\eps)$ worst-case time.
    \end{enumerate}

    \item \textbf{Challenge 3: Improving the Sparse Space-Saving Exponent by $\approx 7.9\times$.}
    In~\cite{GHMY26}, the sparse space exponent is $2 - \sigma/\lceil 8/\eps\rceil$ because their bidirectional distance oracle requires $\lceil 8/\eps\rceil$ rounds to absorb both the landmark radius and the boundary slack. By transforming $G$ into a maximum-degree-$3$ graph via zero-weight incidence paths, a $B$-round bidirectional search (in the spirit of Agarwal--Godfrey~\cite{AG13}) crosses a strict landmark ball and exits its boundary in a single step. Pairing this degree-$3$ oracle with a decoupled threshold $K'$ and scaled-tail Kruskal correction sharpens the round parameter to $B_2 = \lceil 2.01/\eps\rceil$ and doubles the numerator from $\sigma$ to $2\sigma$, improving the space-saving exponent by $\approx 7.9\times$.

    \item \textbf{Challenge 4: Breaking the $\sqrt{n}$ Barrier on Planar and $H$-Minor-Free Graphs.}
    On planar and $H$-minor-free graphs, bipartite portal covers~\cite{BFN19} of degree $P = O_H(\eps^{-1}\log^2 n)$ immediately give a $(4+\eps)$-approximation in $\tO_{H,\eps}(t)$ time (and we prove $4+2\rho$ is sharp for naive portal leaf-pruning). Reaching $(2+\eps)$ below $\sqrt{n}$ requires avoiding both an $O(\sqrt{n})$-sized representative clique and $\log D$ distance-scale hierarchies. We achieve $\tO_{H,\eps}(t n^{1/3})$ worst-case time via a \emph{two-level representative-star epoch hierarchy}: partitioning the portal-MST Euler tour into $n^{1/3}$-sized heavy representative clusters and connecting cluster representatives across a sparse portal-mediated star hierarchy, de-amortized over $n^{1/3}$-length epochs in near-linear $\tO_{H,\eps}(tn)$ space.

    \item \textbf{Challenge 5: Sublinear Bursty Deletions Without the Triangle Inequality.}
    For deletions-only and bursty deletions, the List-of-Lengths algorithms of~\cite{MBSK26} rely on exact cheapest-live-cut queries to preserve their path invariant. We exhibit a concrete counterexample showing that the sparse certificate $H = J_A \cup K_S$ fails to preserve exact metric cut minima. Our \emph{Exact Surrogate-Cut Lemma} resolves this cleanly: assigning every pair $(u,v)$ a fixed surrogate key $w(u,v) = \min_z 2\max\{d_G(u,z), d_G(v,z)\}$ over shared radial or portal centers $z$ (or minimum LCA height on ultrametric covers) guarantees $d_G \le w \le \beta d_G$ and preserves \emph{every cut minimum of $w$ exactly} on every live subset. Remarkably, all path-invariant and threshold-counting proofs of~\cite{MBSK26} carry over verbatim to $w$ \emph{without requiring the triangle inequality for $w$}, immediately bringing every bursty deletion regime into $\tO_k(t n^{1/k})$ or $\polylog / n^{o(1)}$ worst-case time.

    \item \textbf{Challenge 6: Near-Linear Dense Batch Rebuilds via Pooled Hierarchical Lists.}
    When a mixed burst has size $b \gg n^{1/2+o(1)}$ on a dense graph ($m_G = \Theta(n^2)$), serializing updates costs $\tO(b\sqrt{n}/\eps) \gg n$. To rebuild a $(2+\eps)$-approximate Steiner tree from scratch in near-linear time $\tO(r + n^{1+o(1)}\eps^{-2})$ using only $O(n^2)$ preprocessed sorted neighbor lists, we stack $\ell = \Theta(\sqrt{\log n})$ levels of shrinking representative sets $S_i$ (obtained by partitioning the doubled Euler tour of an initial radial MST) and insert only $S_i$ into level-$(i+1)$ strict-ball and single-nearest-pivot lists. Pooling all $\ell$ levels by center ensures that the shallowest-vertex distance minimum $c_z$ remains monotone nonincreasing across all scale switches.
\end{itemize}

\subsection{Related Work}
\label{sec:related}

\noindent\textbf{Offline and Metric-Space Dynamic Steiner Tree.}
Offline metric Steiner tree is NP-hard, with the best known polynomial-time approximation ratio $\ln 4 + \eps < 1.39$~\cite{BGRS10}; without an offline Steiner oracle, the MST heuristic~\cite{KMB81,TM80} achieves a tight ratio of $2$. Imase and Waxman~\cite{IW91} initiated the dynamic metric Steiner tree problem, proving a tight $\Theta(\log |A|)$ competitive ratio without recourse and an $O(1)$-competitive algorithm with $O(n^{3/2})$ total edits. Subsequent work~\cite{MSVW12,GGK16,GK14} developed amortized and worst-case recourse algorithms, culminating in \cite{MBSK26}, who achieved $(2+\eps)$-competitiveness with deterministic worst-case recourse across fully-dynamic ($O(\eps^{-2}\ln(2/\eps))$ edits), insertions-only ($O(1/\eps)$ swaps), deletions-only ($O(1/\eps)$ edits), and bursty insertion/deletion regimes (extending the no-recourse bursty model of Sharma and Busch~\cite{SB17}) in the abstract finite metric-space model.

\vspace{1mm}
\noindent\textbf{Sublinear-Time Dynamic Steiner Tree on Weighted Graphs.}
\cite{LOP15} initiated the study of sublinear update time for dynamic Steiner tree on weighted graphs using dynamic distance oracles and metric embeddings, obtaining randomized expected amortized $(6+\eps)$-approximation in $\tO_\eps(\sqrt{n}\log D)$ time and $(8k-4)$-approximation in $\tO_k(n^{1/k}\log D)$ time on general graphs, and $(2+\eps)$ in $\tO_\eps(\sqrt{n}\log D)$ amortized time on planar graphs. \cite{GHMY26} eliminated both randomization and $\log D$ dependence, achieving deterministic $(2+\eps)$-approximation in $\tO(\sqrt{n}/\eps)$ amortized time ($O_\eps(n^2)$ space) on dense graphs and $\tO_\eps(n^{1/2+\sigma})$ amortized time with $\tO_\eps(n^{2-\sigma/\lceil 8/\eps\rceil})$ space on sparse graphs, leaving worst-case update time, constant worst-case recourse, tighter sparse space, sub-$\sqrt{n}$ planar/structured bounds, and bursty graph updates open.

\vspace{1mm}
\noindent\textbf{Dynamic MSF Oracles, Metric Covers, and Fine-Grained Lower Bounds.}
Our framework treats comparison-based dynamic MSF maintenance as a modular black box, instantiating it with Holm, de~Lichtenberg, and Thorup~\cite{HdLT01} ($O(\log^4 n)$ deterministic amortized), Meierhans, Probst~Gutenberg, and Yeh~\cite{MPGY26} ($\tO(1)$ randomized adaptive worst-case), and Chuzhoy, Gao, Li, Nanongkai, Peng, and Saranurak~\cite{CGLNPS20} / Nanongkai, Saranurak, and Wulff-Nilsen~\cite{NSW17} ($n^{o(1)}$ deterministic worst-case). To compress space and time across graph classes, we build on deterministic $k$-level bunches~\cite{RTZ05}, sparse distance oracles of stretch $< 2$~\cite{AG13}, minor-free portal covers~\cite{BFN19}, and deterministic polynomial-time doubling ultrametric covers~\cite{FL22}. Our conditional update-time barriers reduce from the Online Matrix-Vector Multiplication (OMv) conjecture of Henzinger, Krinninger, Nanongkai, and Saranurak~\cite{HKNS15}.

\section{Model, Primitives, and Dynamic MSF Interface}
\label{sec:model}

\subsection{Graph Model, Update Regimes, and Benchmarks}

Let $G = (V, E, w)$ be a connected, undirected graph with $n = |V|$ vertices, $m_G = |E|$ edges, and positive edge weights $w: E \to \mathbb{R}_{>0}$, inducing the shortest-path metric $d_G: V \times V \to \mathbb{R}_{\ge 0}$. The \emph{metric spread} is $D = \frac{\max_{u \ne v} d_G(u,v)}{\min_{u \ne v} d_G(u,v)}$. Every algorithm in this paper is \emph{spread-independent}: neither its approximation ratio, nor its update time, nor its space, nor its recourse depends on $D$.

After a polynomial-time preprocessing phase on $G$, an \emph{adaptive adversary} issues a sequence of terminal updates to the live terminal set $A \subseteq V$ (initially $A_0 = \emptyset$ for fully-dynamic and insertions-only regimes, or an initial terminal set $A_0 \subseteq V$ for deletions-only). In the \emph{single-update model}, each step inserts one vertex into $A$ or deletes one vertex from $A$. In the \emph{bursty model} (following~\cite{MBSK26,SB17}), each nonempty step $q \in \{1, \dots, m\}$ reveals a burst of $i$ terminal insertions and $d'$ terminal deletions with total size $r = i + d' \le b$, and the algorithm reports one updated tree at the end of the burst.

At the end of each step, the algorithm maintains an explicit spanning tree $R$ of $A$ with $A \subseteq V(R) \subseteq V$ (where vertices in $V(R) \setminus A$ are \emph{dead} or \emph{Steiner} vertices, and each edge $e = (u,v) \in E(R)$ has weight $\ell_e \ge d_G(u,v)$ representing a shortest path in $G$). Let $\OPT(A)$ denote the weight of an optimal Steiner tree of $A$ in $(V, d_G)$ and $W = w(\MST(A))$ the weight of a terminal MST of $A$; by doubling an optimal Steiner tree and shortcutting to $A$, there exists a cyclic tour $P$ of $A$ satisfying
\[
\OPT(A) \;\le\; W \;\le\; w(P) \;\le\; 2\,\OPT(A).
\]
An algorithm is \emph{$c$-approximate} (or \emph{$c$-competitive}) if $w(R) \le c \cdot \OPT(A)$ after every step. Its \emph{worst-case edge recourse} is the maximum symmetric difference $|E(R_{\mathrm{old}}) \triangle E(R)|$ per update (or per burst). A \emph{strict edit} adds or removes one edge of $R$; a \emph{swap} removes one tree edge and adds one crossing edge. Under \emph{Extension Lock}, every dead vertex is maintained at degree $\ge 3$ by pruning dead leaves ($1$ edit) and suppressing dead degree-$2$ vertices via direct metric shortcuts ($3$ edits), so $s$ swaps per burst of size $r \le b$ cost at most $4r + 8s$ strict edits (and $i + 2s$ strict edits for insertions-only). Under \emph{free dead-subtree pruning} (Section~\ref{sec:bursty}), discarding a maximal terminal-free hanging subtree is not charged to the swap budget.

\medskip
\noindent\textbf{Cost Queries and Explicit Subgraph Reporting.}
Every algorithm in this paper maintains the certified tree weight $w(R)$ in $O(1)$ query time and enumerates the maintained shortest-path tree $R$ in $O(|V(R)|)$ time. Whenever an explicit \emph{subgraph} Steiner tree $T_G \subseteq G$ (composed strictly of edges from $E$) is required, running Mehlhorn's $2$-approximate Voronoi Steiner tree algorithm~\cite{KMB81} on $G$ with terminal set $V(R)$ (following~\cite[Section~7.3]{GHMY26}) materializes a subgraph spanning $A$ in $O(m_G + n\log n)$ time whose total edge weight is at most $w(R)$, even when $V(R)$ contains retained dead Steiner vertices.

\subsection{Modular Dynamic MSF Oracle Interface}
\label{sec:msf-interface}

All our algorithms maintain sparse auxiliary graphs $H$ on $V$ (or $V \cup \mathcal{P}$) whose edge weights are evaluated by exact comparison. To separate our Steiner-tree constructions from advances in dynamic graph connectivity, we encapsulate dynamic Minimum Spanning Forest maintenance in a clean black-box contract.

\begin{definition}[{\bf Comparison-Based Dynamic MSF Oracle}]
\label{def:msf-oracle}
A dynamic MSF oracle $\mathcal{M}$ on a vertex set of size $n$ supports:
\begin{enumerate}[leftmargin=1.5em]
    \item \texttt{Init}$(n, r)$: initializes an empty-edge graph on $n$ vertices configured for up to $r$ elementary edge insertions/deletions in setup time $I_{\mathrm{setup}}(n, r)$ and base space $S_{\mathrm{base}}(n, r)$.
    \item \texttt{InsertEdge}$(u, v, \omega)$ and \texttt{DeleteEdge}$(u, v)$: updates the dynamic graph $H$ in per-edge time $T_{\mathrm{MSF}}(n)$ (amortized or worst-case, deterministic or randomized against an adaptive adversary) and outputs the exact MSF edge exchange (at most one leaving edge $e_{\mathrm{out}}$ and one entering edge $e_{\mathrm{in}}$) in $O(1)$ time.
    \item \texttt{Weight}$()$ and \texttt{PathMax}$(u, v)$: returns the current MSF weight in $O(1)$ time and the maximum-weight edge on the unique MSF path between $u$ and $v$ in $O(\log n)$ worst-case time (maintained via a standard top-tree / link-cut tree updated on each MSF exchange).
\end{enumerate}
Define the effective per-edge oracle parameter $t = t_{\mathrm{MSF}} := 1 + T_{\mathrm{MSF}}(n) + I_{\mathrm{setup}}(n, r)/r$.
\end{definition}

We instantiate Definition~\ref{def:msf-oracle} with three standard dynamic MSF regimes:
\begin{itemize}[leftmargin=1.5em]
    \item \textbf{Deterministic Amortized:} Holm, de~Lichtenberg, and Thorup~\cite{HdLT01} yields $t = O(\log^4 n) = \tO(1)$ deterministic amortized time and $O(m + n)$ space.
    \item \textbf{Randomized Adaptive Worst-Case:} Meierhans, Probst~Gutenberg, and Yeh~\cite{MPGY26} yields $t = \tO(1)$ worst-case time against an adaptive adversary with high probability.
    \item \textbf{Strictly Deterministic Worst-Case:} Chuzhoy, Gao, Li, Nanongkai, Peng, and Saranurak~\cite{CGLNPS20} (building on~\cite{NSW17}) yields $t = n^{o(1)}$ strictly deterministic worst-case time.
\end{itemize}

\begin{remark}[{\bf White-Box Augmentation for~\cite{MPGY26}'s Interface}]
\label{rem:mpgy-audit}
Because~\cite{MPGY26} states its main theorem in terms of maintaining the MSF implicitly without explicitly reporting entering/leaving edge IDs or empty-start space, two lightweight white-box augmentations realize Definition~\ref{def:msf-oracle}: (i)~storing the bitwise XOR of incident MSF edge IDs on the persistent link-cut trees of~\cite{MPGY26} recovers the unique entering/leaving edge ID in $O(1)$ time per exchange without scanning across version switches; and (ii)~initializing on a dummy $\lceil\sqrt{r}\rceil$-clique plus an $n$-vertex star of weight $+\infty$ fixes the physical graph size at $\Theta(r + n)$ for empty-start setup, with w.h.p.\ failure exponents tuned for a union bound over the polynomial update horizon.
\end{remark}

\begin{lemma}[{\bf Periodic MSF Space-Rebuilding}]
\label{lem:periodic-msf-space}
Let $\mathcal{M}$ be a dynamic MSF oracle with per-edge worst-case time $T_{\mathrm{MSF}}(n)$, setup time $I_{\mathrm{setup}}(n, r) = O(r \cdot T_{\mathrm{MSF}}(n))$, and space at most $O((m_0 + r)\cdot g(n))$ during a life of at most $r$ elementary edge edits on an $m_0$-edge graph (where $g(n) = t \log^{O(1)} n$). Then for any graph $H$ whose edge count never exceeds $M_H$, we can maintain $\MSF(H)$ in $O(t)$ worst-case time per elementary edge edit and total space $O(M_H \cdot g(n))$ unconditionally over an arbitrary (unbounded) sequence of updates.
\end{lemma}

\begin{proof}
Set the epoch length to $r = M_H$ elementary edge edits. We maintain two MSF instances, $\mathcal{M}_{\mathrm{act}}$ (active) and $\mathcal{M}_{\mathrm{bg}}$ (background), together with a static edge-table $E_{\mathrm{cur}}$ storing the current $\le M_H$ edges of $H$. At the start of an epoch of $r$ elementary edits, we snapshot $E_{\mathrm{snap}} = E_{\mathrm{cur}}$ ($|E_{\mathrm{snap}}| \le M_H$) and initialize a fresh empty-start instance $\mathcal{M}_{\mathrm{bg}}$ via \texttt{Init}$(n, 3M_H)$. During each of the next $r = M_H$ elementary edits to $H$: (1)~apply the edit to $\mathcal{M}_{\mathrm{act}}$ and log it in a FIFO queue $Q$; (2)~advance $\mathcal{M}_{\mathrm{bg}}$ by executing $\lceil |E_{\mathrm{snap}}|/r \rceil + 2 \le 3$ elementary operations (inserting from $E_{\mathrm{snap}}$, then draining two logged edits from $Q$ per step). After $r$ edits, $\mathcal{M}_{\mathrm{bg}}$ represents the exact current graph $H$ after at most $2M_H$ edits; promote $\mathcal{M}_{\mathrm{bg}}$ to $\mathcal{M}_{\mathrm{act}}$, reclaim the old $\mathcal{M}_{\mathrm{act}}$, and start a new epoch. Every live instance processes at most $3M_H$ edits, bounding total space unconditionally by $O(M_H \cdot g(n))$ and worst-case time per elementary edit by $O(t)$.
\end{proof}

\subsection{Graph Covers, Distance Oracles, and Unified Notation}
\label{sec:covers-notation}

Across Sections~\ref{sec:dense}--\ref{sec:bursty}, we use four deterministic polynomial-time preprocessing primitives on $G = (V, E, w)$:
\begin{itemize}[leftmargin=1.5em]
    \item \textbf{$k$-Level Radial Bunches~\cite{RTZ05}:} For any fixed integer $k \ge 2$, a deterministic hierarchy $V = A_0 \supseteq A_1 \supseteq \dots \supseteq A_{k-1} \supseteq A_k = \emptyset$ where every vertex $v \in V$ has a bunch $B(v) \subseteq V$ of size $|B(v)| = \tO_k(n^{1/k})$ containing its nearest pivot $p_i(v) \in A_i$ at every level $i < k$, such that every pair $(u, v)$ shares a center $z \in B(u) \cap B(v)$ with $2\max\{d_G(u,z), d_G(v,z)\} \le 2k\, d_G(u,v)$. Total list space is $\tO_k(tn^{1+1/k})$.
    \item \textbf{Minor-Free Portal Covers~\cite{BFN19}:} For any fixed minor-free graph family (including planar graphs) and accuracy $\rho \in (0,1)$, a deterministic polynomial-time collection of portals $\mathcal{P}$ where each vertex $v \in V$ connects to at most $P = O_H(\rho^{-1}\log^2 n)$ portals such that for all $u, v \in V$,
    \[
    d_G(u, v) \;\le\; \min_{z \in \mathcal{P}} \bigl(d_G(u, z) + d_G(z, v)\bigr) \;\le\; (1+\rho)\, d_G(u, v).
    \]
    \item \textbf{Doubling Ultrametric Covers~\cite{FL22}:} For any graph whose induced metric has doubling dimension $d$ and any $\rho \in (0,1)$, a deterministic polynomial-time collection of $L = (2/\rho)^{O(d)}$ dominating ultrametrics (hierarchically separated trees) $T_1, \dots, T_L$ on $V$ such that for every $u, v \in V$, $d_G(u,v) \le \min_{\ell \in [L]} d_{T_\ell}(u,v) \le (1+\rho)\, d_G(u,v)$.
    \item \textbf{Bidirectional Sparse Distance Oracle~\cite{AG13}:} On a sparse graph $G$ ($m_G = \tO(n)$) transformed to maximum degree $3$ via zero-weight incidence paths, a $B$-round bidirectional ball oracle parameterized by $\sigma \in (0, 1/4]$ that answers thresholded distance queries in $\tO(4^B n^{2\sigma})$ time using $\tO(n^{2 - 2\sigma/B})$ space (detailed in Section~\ref{sec:sparse}).
\end{itemize}

\noindent\textbf{Global Notation Summary.}
For readability across all sections and tables, we fix the following notation throughout the paper:
\[
a = \frac{1}{\eps} > 1, Q = 2+\eps, \quad s_1 = j = a\ln(2a), s_2 = J = a^2\ln(2a),  \alpha = 4k-2, N = n^{1/k},\]
\[
X = n^{1/2+\sigma}\; (0 < \sigma \le 1/4), B_2 = \lceil 2.01a \rceil, B_4 = 2\lceil 4.1a \rceil, Z(B) = n^{2 - 2\sigma/B},
\]
\[
F_s(B) = (4^B + t) a X, P = O_H(a\log^2 n), L = (2a)^{O(d)}, F_d = t a \sqrt{n} + E,
\]
where $E = n g^2 \cdot \mathbf{1}_{\{1/u \ge \sqrt{n}/g^2\}}$ ($u = \eps/10^5$, $g = t\log^{O(1)} n$) is the strict-$O(n^2)$-space switch term (which is absorbed into $t a \sqrt{n}$ whenever $t = \tO(1)$).

\section{Dense General Graphs: Worst-Case Time, Strict $O(n^2)$ Space, and Constant Recourse}
\label{sec:dense}

In this section, we treat general weighted graphs $G = (V, E, w)$ where we allow strict $O(n^2)$ space (with \emph{zero} $\eps$-dependence). In Section~\ref{sec:dense-deamort}, we first de-amortize the two-level sparse certificate of Giliberti, Hajiaghayi, Mahdavi, and Yang~\cite{GHMY26} using four rotating dynamic forests and our Periodic MSF Space-Rebuilding lemma (Lemma~\ref{lem:periodic-msf-space}), resolving their open problem on worst-case update time while stripping $\eps$ from space. In Section~\ref{sec:dense-const-rec}, we combine this graph certificate with the metric-space subdivision, redirection, and birth-index primitives of Maharjan, Bhattarai, Sharma, and Kulkarni~\cite[Section~7.2]{MBSK26} (imported as black boxes below) to achieve $(2+\eps)$-approximation, $O(\eps^{-2}\ln(2/\eps))$ worst-case edge recourse, strict $O(n^2)$ space, and $\tO(t\sqrt{n}/\eps + E)$ worst-case update time. Finally, Section~\ref{sec:dense-monotone} establishes the dense insertions-only ($\lceil 1 + 12/\eps \rceil$ swaps) and Extension Lock ($4+\eps$) theorems.

\medskip
\noindent\textbf{Preprocessing.}
Given $G = (V, E, w)$, we compute all-pairs shortest-path distances $d_G(u, v)$ in $O(n(m_G + n\log n))$ time and store, for every $v \in V$, its sorted list of all other vertices by nondecreasing distance $d_G(v, \cdot)$ in $O(n^2)$ space. All tie-breaking uses fixed total orders on vertices and pairs.

\subsection{De-Amortizing Two-Level Certificates with Strict $O(n^2)$ Space}
\label{sec:dense-deamort}

Recall the two-level certificate paradigm of~\cite{GHMY26}: given a live terminal set $A \subseteq V$ and a sample of landmarks $S \subseteq V$ with $|S| = \tO(n/K_L)$ hitting every vertex's $K_L$-nearest-neighbor ball (constructed deterministically in $\tO(n^2)$ time via a standard greedy hitting set), let $J_A$ be the \emph{radial list graph} that, for every center $z \in V$ (either a vertex in $S$ or a vertex whose $K_L$-ball contains $u$), connects consecutive active terminals in the sorted distance list of $z$ by edges of weight $d_G(u, v)$, together with the \emph{representative clique} $K_S$ on a compressed set of $O(n/K_L)$ terminal representatives.

To eliminate~\cite{GHMY26}'s $\Omega(n/\eps^2)$ worst-case rebuild spikes and $O_\eps(n^2)$ space blowup simultaneously, we introduce two mechanisms:
\begin{enumerate}[leftmargin=1.5em]
    \item \textbf{Four-Forest Rotating Epoch Schedule:} Fix accuracy parameter $u \in (0, 1)$ (we set $u = \eps/1000$ for constant recourse and $u = \eps/20$ for the pure de-amortized baseline). Set the block length and landmark list budget to $B_{\mathrm{blk}} = \lceil \sqrt{n} \rceil$ and $K_L = \min\{n, \lceil \sqrt{n}/u \rceil\}$, and widen the heavy-edge deletion trim of each snapshot MST from $\lceil \sqrt{n} \rceil$ to $2B_{\mathrm{blk}} + p_G$ (where $p_G = \tO(n/K_L) = \tO(u\sqrt{n})$ is the number of landmarks). We maintain four rotating instances of the certificate graph $H = J_A \cup K_S$ in epochs of $B_{\mathrm{blk}}$ updates: at any step, one instance is \emph{serving}, one is \emph{retiring}, one is \emph{building} a fresh snapshot representative set $S_{\mathrm{rep}}$ (spreading the $O(n)$ tour walk and $O(|S_{\mathrm{rep}}|^2)$ clique construction evenly at $\tO(t\sqrt{n}/u)$ work per update), and one is \emph{replaying} the updates that arrived during the build epoch at double speed.
    \item \textbf{Strict $O(n^2)$ Space Switch ($E$-Term):} Let $g = t\log^{O(1)} n$ be the per-edge space factor of the dynamic MSF oracle under Lemma~\ref{lem:periodic-msf-space}.
    \begin{itemize}[leftmargin=1.5em]
        \item \emph{Standard Regime ($1/u < \sqrt{n}/g^2$):} We have $K_L = \lceil \sqrt{n}/u \rceil < n/g^2$, so the total number of edges in $H = J_A \cup K_S$ is $M_H = \tO(n K_L + (n/K_L)^2) = \tO(n^2/g^2)$. By Lemma~\ref{lem:periodic-msf-space}, the periodic MSF instances use $O(M_H \cdot g) = O(n^2/g) = o(n^2)$ space unconditionally.
        \item \emph{Ultra-High-Accuracy Regime ($1/u \ge \sqrt{n}/g^2$):} Partition $V$ into $\lceil n/b_{\mathrm{blk}} \rceil$ static blocks of size $b_{\mathrm{blk}} = \lceil g^2 \rceil$. For each pair of blocks $(V_i, V_j)$, maintain the exact Kruskal forest of live terminals in $V_i \cup V_j$ (at most $2b_{\mathrm{blk}}$ edges per pair). The union $H_{\mathrm{blk}}$ across all block pairs has $M_H = O(n^2/b_{\mathrm{blk}}) = O(n^2/g^2)$ edges (preserving $o(n^2)$ MSF space under Lemma~\ref{lem:periodic-msf-space}) and preserves $\MST(A)$ \emph{exactly}. Updating a terminal modifies only the $\lceil n/b_{\mathrm{blk}}\rceil$ block pairs containing it, taking $\tO(n b_{\mathrm{blk}} + n t) = \tO(n g^2)$ worst-case time---defining the switch surcharge $E := n g^2 \cdot \mathbf{1}_{\{1/u \ge \sqrt{n}/g^2\}}$, which is identically $0$ whenever $1/u < \sqrt{n}/g^2$ and absorbed into $\tO(t\sqrt{n}/\eps)$ whenever $t = \tO(1)$.
    \end{itemize}
\end{enumerate}

\begin{theorem}[{\bf De-Amortized Dense $(2+\eps)$-Steiner Tree in Strict $O(n^2)$ Space}]
\label{thm:dense-result1}
For any $n$-vertex weighted graph $G$ and $0 < \eps < 1$, there is an adaptive-adversary algorithm that preprocesses $G$ in $\tO(n(m_G + n) + t n^2)$ time, uses strict $O(n^2)$ space (independent of $\eps$), and maintains a $(2+\eps)$-approximate Steiner tree in $\tO(t\sqrt{n}/\eps + E)$ worst-case update time and $\tO(\sqrt{n}/\eps)$ worst-case edge recourse, with zero dependence on metric spread $D$.
\end{theorem}

\begin{proof}
In the ultra-high-accuracy regime $1/u \ge \sqrt{n}/g^2$, $H_{\mathrm{blk}}$ preserves $\MST(A)$ exactly, so $\MSF(H_{\mathrm{blk}})$ achieves ratio $2$ with $\tO(ng^2) = \tO(E)$ worst-case time and $o(n^2)$ MSF space. In the standard regime $1/u < \sqrt{n}/g^2$, each active serving instance was snapshotted at most $2B_{\mathrm{blk}}$ updates earlier. Because the snapshot MST was trimmed by removing its $2B_{\mathrm{blk}} + p_G$ heaviest edges, at most $2B_{\mathrm{blk}}$ terminals from the snapshot have been deleted, so the surviving trimmed snapshot weight satisfies $W_{\mathrm{snap}} \le 8\,\OPT(A)$ by~\cite[Lemma~5.1]{GHMY26}. Partitioning the doubled Euler tour of the trimmed snapshot into intervals of length $\Theta(u W_{\mathrm{snap}}/p_G)$ yields $O(p_G/u)$ representatives; inserting all live arrivals since the snapshot adds at most $2B_{\mathrm{blk}}$ representatives, keeping $|S_{\mathrm{rep}}| = O(p_G/u + B_{\mathrm{blk}}) = \tO(\sqrt{n})$. Each update edits at most $K_L = O(\sqrt{n}/u)$ radial-list edges and $O(|S_{\mathrm{rep}}|)$ clique edges across the four rotating forests, taking $\tO(t\sqrt{n}/\eps)$ worst-case time and incurring at most $\tO(\sqrt{n}/\eps)$ MSF edge changes. Total MSF space is $O(M_H \cdot g) = o(n^2)$ by Lemma~\ref{lem:periodic-msf-space}, so total space (including sorted neighbor lists) is strict $O(n^2)$.
\end{proof}

\subsection{Constant Worst-Case Recourse in $\tO(t\sqrt{n}/\eps)$ Worst-Case Time}
\label{sec:dense-const-rec}

We now upgrade Theorem~\ref{thm:dense-result1} from $\tO(\sqrt{n}/\eps)$ recourse to \emph{constant} worst-case recourse $O(\eps^{-2}\ln(2/\eps))$ while preserving the exact same $\tO(t\sqrt{n}/\eps + E)$ worst-case update time and strict $O(n^2)$ space. Following~\cite{MBSK26}, we maintain a persistent abstract tree $T$ on distinct vertices of $V$ containing $A$ (retaining dead degree-$2$ vertices as \emph{subdivisions} and reporting the suppressed projection $R = \pi(T)$), with parameters
\[
u = \frac{\eps}{10^5}, \qquad K = 1+u, \qquad K' = K\bigl(1 + \tfrac{u}{16}\bigr), \qquad k = \lceil 100/u \rceil, \qquad \lambda = \frac{u}{10^4},
\]
\[
\delta = \frac{\lambda u}{100\ln k}, \qquad p = \lceil 20\lambda/\delta \rceil, \qquad C = K^p, \qquad s_2 = \lceil 100/\delta \rceil = O(\eps^{-2}\ln(2/\eps)).
\]

\medskip
\noindent\fbox{\begin{minipage}{\dimexpr\textwidth-2\fboxsep-2\fboxrule\relax}
\textbf{Algorithm 1: Dense Fully-Dynamic $(2+\eps)$-Steiner Tree with Constant WC Recourse}
\smallskip
\hrule
\smallskip
\footnotesize
\textbf{Persistent State:} (i) Rotating two-level live certificate $H = J_A \cup K_S$ (with widened trim $2B_{\mathrm{blk}} + p_G$) and its dynamic $\MSF(H)$; (ii) a depth-$4$ arbitrary-vertex radial list graph $H_{\mathrm{arb}}$ on $V(T)$ (switching to depth $\lceil \log_2 n\rceil$ if $a > n^{1/4}$); (iii) persistent abstract tree $T$ maintained in a balanced top-tree supporting the Local Redirection index (Lemma~\ref{lem:local-redirection}) and an Asymmetric Euler-Tour Birth Index (Lemma~\ref{lem:asymmetric-birth}).
\begin{enumerate}[leftmargin=1.5em]
    \item \textbf{Update Event (Insert / Delete $v$):}
    \begin{itemize}[leftmargin=1.2em]
        \item Update the rotating certificate $H$ and $\MSF(H)$ in $\tO(t\sqrt{n}/u + E)$ worst-case time.
        \item \emph{Insert $v$:} If $v \in V(T)$, reactivate and expose its permanent leaf in $T$. Otherwise, extract $v$'s permanent leaf from the inactive sequence and query the Asymmetric Birth Index (Lemma~\ref{lem:asymmetric-birth}) to attach $v$ to an active vertex $y \in V(T)$ satisfying $d_G(v, y) \le 3\, d_G(v, V(T))$.
        \item \emph{Delete $v$:} Unmark $v$ and park pruned dead-leaf intervals into the inactive sequence.
    \end{itemize}
    \item \textbf{Scored Slots (repeat $s_2 = \lceil 100/\delta \rceil$ times):} Select the maximum-score candidate among:
    \begin{itemize}[leftmargin=1.2em]
        \item \emph{Live exchange (score $D$):} Cut edge $e \in T$ of length $D$ admitting a crossing edge in $\MSF(H)$ of length $F < D/K'$ (found in $O(\log n)$ time via a priority queue over discounted edges of $T$ paired with $\MSF(H)$ path-max queries).
        \item \emph{Arbitrary-pair exchange (score $D/C$):} Cut $e \in T$ of length $D$ admitting a crossing edge in $\MSF(H_{\mathrm{arb}})$ of length $F < D/C$.
        \item \emph{Local redirection (score $q$):} Query the top-tree Local Redirection index (Lemma~\ref{lem:local-redirection}) in $\tO(\log(1/\eps))$ worst-case time for a maximum-score empty quotient node of estimated degree $\le 3k/4$ and a live witness $r$ within travel $0.6k^6 q$; redirect a heavy incident edge $vw$ to $rw$.
        \item \emph{Compression (preferred on ties):} Contract a maximal subdivision path with sum $S$ and max edge $H$ (score $S/16$ if $H \le S/16$, or smaller end length $z$ if both ends $\ge z$ and interior sum $\le 16z$).
    \end{itemize}
    \item \textbf{Sorted-Pair Kruskal Output Correction (on a copy of $T$):} Compute $W_H = w(\MSF(H))$ in $O(1)$ time and set cutoff $B = u W_H / 4$. Identify the $h_T \le 8/u$ heavy edges of $T$ ($\ell_e \ge B$), contract light components, sort all $\binom{h_T+1}{2} = O(1/u^2)$ pairs of occupied components once by their $\MSF(H)$ path-maximum bottleneck, and greedily add links joining distinct components to output the projected tree $R$.
\end{enumerate}
\end{minipage}}
\medskip

We import three metric-space primitives proved in~\cite[Section~7.2]{MBSK26} as black boxes (which apply directly to the shortest-path metric $(V, d_G)$ and are also reused in Sections~\ref{sec:sparse}--\ref{sec:structured}):

\begin{lemma}[{\bf Joint Integral Repair Across Sparse Certificates~\cite[Section~7.2]{MBSK26}}]
\label{lem:joint-integral}
Fix any update prefix ending with $|A| \ge 2$, let $M = \OPT(A)$, $W = w(\MST(A))$, and $B = u W_H / 4 \in [uM/4, uM]$. For each scale $x \in (0, B]$, let $T_x$ be the starting tree of the scale-$x$ suffix (immediately before the last slot of score $< x$), $L_x$ the number of updates in the suffix, $t_x$ the number of occupied quotient nodes of $T_x$ at $x$, and $H_B(A) = \int_B^\infty N_{\MSF(H_f)}(x)\,dx$ the heavy tail of the final certificate $\MSF(H_f)$. Let $I = \int_0^B L_x\,dx$. Then
\[
\int_0^B (t_x - 1)\,dx \;+\; H_B(A) \;\le\; 2K' M \;+\; 2I \;+\; p_G K' \tau,
\]
where $\tau = u^2 M / (2 p_G)$, so $p_G K' \tau \le u M$.
\end{lemma}

\begin{lemma}[{\bf Local Redirection Top-Tree~\cite[Section~7.2]{MBSK26}}]
\label{lem:local-redirection}
On the compressed persistent tree $T$ (with segment maximum for bottleneck and segment sum for travel), a balanced top-tree of height $\ell = O(\log n)$ maintains a redirection index in $\tO(\log(1/\eps))$ worst-case time per tree edit that, in $O(1)$ time, returns a globally valid redirection candidate $(v, w, r, q)$ with $d_G(r, w) \le k^6 \ell_{vw}$, guaranteed to find a score $\ge x$ whenever $T$ contains an empty quotient node of degree $\le \lfloor k/2 \rfloor$ at scale $x$ whose ordinary occupied child holds a live vertex within stored path length $k^6 x / 2$ of its port.
\end{lemma}

\begin{lemma}[{\bf Asymmetric Euler-Tour Birth Index~\cite[Section~7.2]{MBSK26}}]
\label{lem:asymmetric-birth}
Let $J = \min\{n, \lceil \sqrt{n s_2} \rceil\}$ and $p_{\mathrm{birth}} = \tO(n/J)$. There is a deterministic data structure using $O(nJ + n p_{\mathrm{birth}}) \le O(n^2)$ space that supports every tree edit (birth, reactivation, pruning, subdivision split, compression, and bulk subtree detachment) in $\tO(p_{\mathrm{birth}})$ worst-case time, and answers each terminal birth query by returning an active vertex $y \in V(T)$ with $d_G(v, y) \le 3\, d_G(v, V(T))$ in $\tO(J)$ worst-case time. Over an update with $O(s_2)$ tree edits, total birth-index work is $\tO(J + s_2 p_{\mathrm{birth}}) = \tO(\sqrt{n s_2}) = \tO(\sqrt{n}\,\eps^{-1}\sqrt{\ln(2/\eps)})$ worst-case.
\end{lemma}

\begin{theorem}[{\bf Dense Fully-Dynamic $(2+\eps)$-Steiner Tree with Constant WC Recourse}]
\label{thm:dense-result2}
For any $n$-vertex weighted graph $G$ and $0 < \eps < 1$, Algorithm~1 preprocesses $G$ in $\tO(n(m_G + n) + tn^2)$ time, uses strict $O(n^2)$ space, and maintains a $(2+\eps)$-approximate Steiner tree in $\tO(t\sqrt{n}/\eps + E)$ worst-case update time and $O(\eps^{-2}\ln(2/\eps))$ worst-case edge recourse, with zero dependence on metric spread $D$.
\end{theorem}

\begin{proof}
Computing all-pairs shortest-path distances and sorted neighbor lists on $G$ takes $O(n(m_G + n\log n))$ time and $O(n^2)$ space. Applying Theorem~\ref{thm:dense-result1} for the rotating live certificate $H$ together with Lemmas~\ref{lem:joint-integral}--\ref{lem:asymmetric-birth}~\cite[Section~7.2]{MBSK26} yields $(2+\eps)$-approximation, $O(\eps^{-2}\ln(2/\eps))$ worst-case edge recourse, strict $O(n^2)$ space, and $\tO(t\sqrt{n}/\eps + E)$ worst-case update time (falling back to the exact dense switch when $1/\eps > \sqrt{n}$).
\end{proof}

\subsection{Dense Insertions-Only and Extension Lock}
\label{sec:dense-monotone}

When updates are restricted to terminal insertions, $\OPT(A)$ is monotonically nondecreasing, eliminating dead vertices, subdivisions, redirection, and deletion-collapse blocks. This yields optimal $O(1/\eps)$ worst-case swaps in the same $\tO(t\sqrt{n}/\eps + E)$ worst-case time.

\medskip
\noindent\fbox{\begin{minipage}{\dimexpr\textwidth-2\fboxsep-2\fboxrule\relax}
\textbf{Algorithm 2: Dense Insertions-Only $(2+\eps)$-Steiner Tree with Optimal WC Swaps}
\smallskip
\hrule
\smallskip
\footnotesize
\textbf{Parameters:} $u = \eps/12$, $K = 1+u$, $G_* = K/u$, swap budget $s = \lceil G_* \rceil = \lceil 1 + 12/\eps \rceil$. Maintain the dense live certificate $H = J_A \cup K_S$ (clique error $\le u/2$, list/block length $\lceil \sqrt{n}/u \rceil$, strict-space switch) and its dynamic $\MSF(H)$.
\begin{enumerate}[leftmargin=1.5em]
    \item \textbf{Attachment:} On insertion of terminal $v$, update $H$ and $\MSF(H)$, and attach $v$ to $T$ via its cheapest incident edge in $H$ (with length $f_v$; first terminal free).
    \item \textbf{Discounted MSF Swaps (repeat $s = \lceil 1 + 12/\eps \rceil$ times):} Select a longest tree edge $e \in E(T)$ of length $D$ whose endpoints have $\MSF(H)$ path-maximum $F < D/K$, and replace $e$ by any crossing edge on that $\MSF(H)$ path of length $\le F$ (score $D$; pad with score $0$ if none exists).
\end{enumerate}
\end{minipage}}
\medskip

\begin{lemma}[{\bf Insertion Cap Lemma~\cite[Section~7.2]{MBSK26}}]
\label{lem:cap-lemma}
Fix any scale $x > 0$ and level $z = K^j x$ ($j \ge 0$). For each terminal arrival $v$, let $a_v$ be the minimum score of all subsequent slots (including those in $v$'s own update) and $f_v$ its attachment length in Algorithm~2. Count old components of the scale-$x$ suffix starting tree together with separate suffix labels only for arrivals satisfying $f_v \ge K^j a_v$ (plus the free first terminal). Then the total integrated weight of omitted suffix attachments per arrival $v$ is at most
\[
\sum_{j:\, K^j a_v > f_v} f_v K^{-j} \;\le\; G_* a_v, \qquad \text{where } G_* = \frac{K}{u}.
\]
\end{lemma}

\begin{theorem}[{\bf Dense Insertions-Only and Extension Lock}]
\label{thm:dense-monotone}
For any $n$-vertex weighted graph $G$ and $0 < \eps < 1$ (using strict $O(n^2)$ space and zero spread $D$):
\begin{enumerate}[leftmargin=1.5em]
    \item \textbf{Insertions-Only $(2+\eps)$:} Algorithm~2 maintains a $(2+\eps)$-approximate Steiner tree in $\tO(t\sqrt{n}/\eps + E)$ worst-case update time and $\lceil 1 + 12/\eps \rceil$ worst-case swaps per arrival.
    \item \textbf{Fully-Dynamic Extension Lock $(4+\eps)$:} Running the Extension Lock primal core~\cite[Theorem~3.2]{MBSK26} over the rotating certificate $H$ maintains a $(4+\eps)$-approximate Steiner tree in $\tO(t\sqrt{n}/\eps + E)$ worst-case update time and $O(\eps^{-1}\ln(2/\eps))$ worst-case edge edits per update.
\end{enumerate}
\end{theorem}

\begin{proof}
Immediate from~\cite[Section~7.2]{MBSK26} applied to the shortest-path metric $(V, d_G)$ over the rotating certificate $H$ (Theorem~\ref{thm:dense-result1}) using Lemma~\ref{lem:cap-lemma} for~(1) and the Asymmetric Birth Index (Lemma~\ref{lem:asymmetric-birth} with $J = \lceil\sqrt{n s_1}\rceil$) for~(2).
\end{proof}

\section{Breaking $O(n^2)$ Space on General Graphs: Sparse and Sub-$\sqrt{n}$ Tradeoffs}
\label{sec:sparse}

On general dense graphs, storing all-pairs distances requires $\Theta(n^2)$ space. When the input graph is sparse ($m_G = \tO(n)$), or when we allow a larger constant approximation factor to break the $\sqrt{n}$ update-time barrier, we can reduce space dramatically below $O(n^2)$. In Section~\ref{sec:sparse-bidir}, we construct a degree-$3$ bidirectional distance oracle that improves Giliberti-Hajiaghayi-Mahdavi-Yang's~\cite[Theorem~1.2]{GHMY26} sparse space-saving exponent by a factor of $\approx 7.9\times$ while upgrading amortized time and recourse to worst-case time and constant worst-case recourse. In Section~\ref{sec:subsqrt-general}, we establish exact $(4k-2)$-approximation in $\tO_k(t n^{1/k})$ worst-case time and $\tO_k(t n^{1+1/k})$ space (strictly dominating {\L}\k{a}cki, O\'cwieja, Pilipczuk, Sankowski, and Zych~\cite{LOP15}), together with an $(8k-4+\eps)$ constant-recourse extension.

\subsection{Sparse General Graphs ($m_G = \tO(n)$): $\approx 7.9\times$ Better Space Exponent}
\label{sec:sparse-bidir}

Given a sparse graph $G = (V, E, w)$ with $m_G = \tO(n)$, accuracy $0 < \eps < 1$, and tradeoff parameter $0 < \sigma \le 1/4$, recall our notation $X = n^{1/2+\sigma}$, $B_2 = \lceil 2.01/\eps \rceil$, $B_4 = 2\lceil 4.1/\eps \rceil$, $Z(B) = n^{2 - 2\sigma/B}$, and $F_s(B) = (4^B + t) a X$.

To shrink the bidirectional search radius from $\lceil 8/\eps \rceil$ rounds~\cite{GHMY26} down to $B_2 = \lceil 2.01/\eps \rceil$ rounds while doubling the numerator of the space saving from $\sigma$ to $2\sigma$, we adapt the stretch-$< 2$ oracle of Agarwal and Godfrey~\cite{AG13} to a degree-bounded expansion of $G$.

\medskip
\noindent\fbox{\begin{minipage}{\dimexpr\textwidth-2\fboxsep-2\fboxrule\relax}
\textbf{Algorithm 3: Degree-$3$ Bidirectional Sparse Distance Oracle}
\smallskip
\hrule
\smallskip
\footnotesize
\textbf{Parameters:} Integer rounds $B \ge 2$, tradeoff $0 < \sigma \le 1/4$, prefix size $L = \lfloor n^{2\sigma/B} \rfloor$.
\begin{enumerate}[leftmargin=1.5em]
    \item \textbf{Degree-$3$ Transformation:} Replace every vertex $v \in V$ of degree $d_v > 3$ by a zero-weight path of $d_v$ incidence copies, preserving all shortest-path distances and keeping the expanded graph size at $n' = O(m_G) = \tO(n)$ vertices and maximum degree $\le 3$. Break zero-length ties by source before destination so each source floods its zero-weight component before later tied sources.
    \item \textbf{Deterministic Preprocessing:} Compute a deterministic hitting set $S_{\mathrm{or}} \subseteq V'$ of size $\tO(n'/L)$ hitting every vertex's $L$-nearest prefix in $G'$. Run Dijkstra from every landmark $z \in S_{\mathrm{or}}$ and store all landmark distance rows ($\tO((n')^2/L)$ space) together with each vertex $x$'s strict nearest-landmark ball $C_{\mathrm{or}}(x)$ of size $\le L$ and radius $\rho(x) = d_{G'}(x, z_x)$ ($\tO(n' L)$ space).
    \item \textbf{Query $\texttt{Query}(u, v)$ ($B$ Rounds from Both Sides):} Initialize two frontiers at $u$ and $v$ with walked length $f = 0$ (recording both roots at cost $0$). Repeat $B$ rounds on each side:
    \begin{itemize}[leftmargin=1.2em]
        \item At each frontier state $x$ with walked length $f$, test the landmark upper bound $f + \rho(x) + d_{G'}(z_x, \text{opposite endpoint})$.
        \item Record every vertex $y \in C_{\mathrm{or}}(x)$ with prefix length $f + d_{G'}(x, y)$, and branch through every edge $(y, w)$ leaving $C_{\mathrm{or}}(x)$, recording arrival $w$ at length $f + d_{G'}(x, y) + w(y, w)$ into the next round's frontier.
    \end{itemize}
    Retain the minimum recorded length per side at every visited vertex, test the sum at all common vertices visited by both sides, and return the minimum walk cost found across all landmark tests and common-vertex joins.
\end{enumerate}
\end{minipage}}
\medskip

\begin{lemma}[{\bf Degree-$3$ Bidirectional Oracle Guarantee}]
\label{lem:bidir-oracle}
For any sparse graph $G$ ($m_G = \tO(n)$), integer $B \ge 2$, and $0 < \sigma \le 1/4$, Algorithm~3 preprocesses $G$ in $\tO(Z(B)) = \tO(n^{2 - 2\sigma/B})$ time and space, and answers any pair distance query $(u, v)$ deterministically in $\tO(4^B n^{2\sigma})$ worst-case time with multiplicative stretch at most $1 + \delta_o$, where $\delta_o = 1/B$:
\[
d_G(u, v) \;\le\; \texttt{Query}(u, v) \;\le\; \Bigl(1 + \frac{1}{B}\Bigr)\, d_G(u, v).
\]
\end{lemma}

\begin{proof}
\emph{Space and time:} Since $n' = O(m_G) = \tO(n)$ and $L = \lfloor n^{2\sigma/B} \rfloor$, storing all $|S_{\mathrm{or}}| = \tO(n'/L)$ landmark distance rows and all strict balls of size $\le L$ uses $\tO(n' L + (n')^2/L) = \tO(n^{2 - 2\sigma/B}) = \tO(Z(B))$ time and space (as $n L \le n^{1 + 2\sigma/B} \le n^{2 - 2\sigma/B}$ for $\sigma \le 1/4$, $B \ge 2$). In each round of \texttt{Query}$(u, v)$, because every vertex in $G'$ has degree at most $3$, a strict ball $C_{\mathrm{or}}(x)$ of size $\le L$ has at most $3L$ outgoing edges. Thus expanding $B$ rounds from each endpoint generates at most $2 \sum_{r=0}^B (3L)^r = O(4^B L^B) = O(4^B n^{2\sigma})$ states and takes $\tO(4^B n^{2\sigma})$ worst-case time.

\emph{Stretch:} Since every returned value is the length of an explicit walk in $G'$, $\texttt{Query}(u, v) \ge d_G(u, v)$. Conversely, fix a shortest path $\pi^*$ between $u$ and $v$ in $G'$ of length $d_* = d_G(u, v)$. Trace $\pi^*$ forward from $u$ across the $B$ rounds: at the current vertex $x_r \in \pi^*$ (at distance $f_r$ from $u$), if $\rho(x_r) \le d_*/(2B)$, then by the triangle inequality $d_{G'}(z_{x_r}, v) \le \rho(x_r) + (d_* - f_r)$, so the landmark test returns at most
\[
f_r + \rho(x_r) + d_{G'}(z_{x_r}, v) \;\le\; d_* + 2\rho(x_r) \;\le\; \Bigl(1 + \frac{1}{B}\Bigr) d_*.
\]
Otherwise, $\rho(x_r) > d_*/(2B)$. Because $C_{\mathrm{or}}(x_r)$ is the strict ball of radius $\rho(x_r)$, the first edge along $\pi^*$ leaving $C_{\mathrm{or}}(x_r)$ exits to a vertex $x_{r+1} \in \pi^*$ at distance strictly greater than $d_*/(2B)$ from $x_r$, while recording the entire traversed prefix of $\pi^*$ inside $C_{\mathrm{or}}(x_r)$ and $x_{r+1}$ itself. Symmetrically, tracing $\pi^*$ backward from $v$ either triggers a landmark test of cost $\le (1 + 1/B)d_*$ or advances strictly more than $d_*/(2B)$ per round. If neither side triggers a landmark test within $B$ rounds, then both searches advance strictly past the midpoint $d_*/2$ of $\pi^*$ (even if the midpoint lies strictly inside a single heavy edge, since the exiting edge records its arrival endpoint beyond the midpoint), so both sides record a common vertex on $\pi^*$ with exact prefix lengths summing to $d_*$.
\end{proof}

We now plug Lemma~\ref{lem:bidir-oracle} into our rotating sparse certificate and constant-recourse engines from Section~\ref{sec:dense}.

\begin{theorem}[{\bf Sparse General Graphs: $(2+\eps)$ with Subquadratic Space and Constant WC Recourse}]
\label{thm:sparse-main}
Let $G = (V, E, w)$ be a sparse graph with $m_G = \tO(n)$, $0 < \eps < 1$, and $0 < \sigma \le 1/4$. Let $X = n^{1/2+\sigma}$, $B_2 = \lceil 2.01/\eps \rceil$, $B_4 = 2\lceil 4.1/\eps \rceil$, $Z(B) = n^{2 - 2\sigma/B}$, and $F_s(B) = (4^B + t) a X$. Then with zero dependence on metric spread $D$ and preprocessing time and space $\tO(Z(B_2))$ (resp.\ $\tO(Z(B_4))$ for~(3)):
\begin{enumerate}[leftmargin=1.5em]
    \item \textbf{Sparse Fully-Dynamic $(2+\eps)$ with Constant WC Recourse:} Maintains a $(2+\eps)$-approximate Steiner tree in $\tO(F_s(B_2))$ worst-case update time, $\tO(Z(B_2))$ space, and $O(\eps^{-2}\ln(2/\eps))$ worst-case edge recourse.
    \item \textbf{Sparse Insertions-Only $(2+\eps)$:} Maintains a $(2+\eps)$-approximate Steiner tree in $\tO(F_s(B_2))$ worst-case update time, $\tO(Z(B_2))$ space, and $\lceil 1 + 12/\eps \rceil$ worst-case swaps per arrival.
    \item \textbf{Sparse Extension Lock $(4+\eps)$:} Maintains a $(4+\eps)$-approximate Steiner tree in $\tO(F_s(B_4))$ worst-case update time, $\tO(Z(B_4))$ space, and $O(\eps^{-1}\ln(2/\eps))$ worst-case edge edits.
\end{enumerate}
\end{theorem}

\begin{proof}
Set $K_L = \lceil X \rceil = \lceil n^{1/2+\sigma} \rceil$ and block length $B_{\mathrm{blk}} = \lceil n/X \rceil = \lceil n^{1/2-\sigma} \rceil$, so $|S| = \tO(n/K_L) = \tO(B_{\mathrm{blk}})$ landmarks hit every $K_L$-ball. In the four rotating forests, each snapshot prepares representative groups from a persistent list MSF in one half-block, evaluates the representative clique $K_S$ via Algorithm~3 (Lemma~\ref{lem:bidir-oracle}) using $O(|S_{\mathrm{rep}}|^2)$ oracle queries in the next half-block (costing $B_{\mathrm{blk}}^2 \cdot \tO(4^B n^{2\sigma}) = \tO(4^B n)$ total work, or $\tO(4^B n/B_{\mathrm{blk}}) = \tO(4^B X)$ worst-case work per update), replays updates at quadruple speed, and serves for a half-block. Every update edits at most $\tO(K_L + |S_{\mathrm{rep}}|) = \tO(X)$ list/clique edges and schedules $\tO(a n / X)$ oracle queries, totaling $\tO((4^B + t) a X) = \tO(F_s(B))$ worst-case time per update.

\emph{Space accounting:} Storing $K_L$-nearest lists costs $\tO(n X) = \tO(n^{3/2+\sigma})$, and periodic MSF space (Lemma~\ref{lem:periodic-msf-space}) costs $\tO(t n X) = \tO(n^{3/2+\sigma+o(1)})$. For the Asymmetric Birth Index (Lemma~\ref{lem:asymmetric-birth}), sparse prefixes of size $J = \lceil \sqrt{n s_2} \rceil$ fit whenever $1/u \le n^{1/16}$ (otherwise we fall back to implicit landmark simulation). Since $0 < \sigma \le 1/4$ and $B \ge 3$, we have $3/2 + \sigma \le 7/4 < 29/16 < 11/6 \le 2 - 2\sigma/B$, so all auxiliary structures fit strictly inside the oracle's $\tO(Z(B))$ space.

\emph{Scaled-tail approximation ratio:} With oracle stretch $1 + \delta_o$ ($\delta_o = 1/B_2$), set $u = \min\{\eps/10^5,\, (\eps - 2/B_2)/10^5\} > 0$ (uniformly $B_2 = \lceil 2.01/\eps \rceil$ guarantees $2/B_2 < \eps - 10u$), $K = 1+u$, and $K' = K(1 + u/16)(1 + \delta_o)$. In Lemma~\ref{lem:joint-integral} (Joint Integral Repair), retain the entire scaled tail $K' H_{B/K'}(A)$: for every $x \ge B \ge uM/2$, the representative clique test connects every metric pair at distance $< x/K'$ inside the final certificate $H_f$ below threshold $x$, so $K' H_{B/K'}(A)$ pays the sorted-pair Kruskal output correction directly. With cutoff $B \le 2uM$ (estimated from $w(\MSF(H_f))$), combining Lemma~\ref{lem:joint-integral} with Lemma~\ref{lem:local-redirection} bounds the final reported ratio by
\[
(1 + 0.00021u)(1 + 0.081u)(2 + u/8) K' + 0.20 K u + 2.41 u \;<\; 2 + \frac{2}{B_2} + 10u \;<\; 2 + \eps,
\]
with at most $h_T \le 8/u$ heavy edges corrected in $\tO(1/u^2)$ time and $O(s_2) = O(\eps^{-2}\ln(2/\eps))$ worst-case edits. For~(2), running Algorithm~2 with $K' = K(1+u/16)(1+\delta_o)$ and $\lceil K/u \rceil$ swaps via Lemma~\ref{lem:cap-lemma} yields $(2 + u/8)K' M < (2+\eps)M$ in $\lceil 1 + 12/\eps \rceil$ swaps. For~(3), running Extension Lock with $B_4 = 2\lceil 4.1/\eps \rceil$ absorbs $1+\delta_o$ into $(4+\eps)$ with $O(s_1)$ worst-case edits.
\end{proof}

\subsection{General Graphs Below $\sqrt{n}$: Exact $(4k-2)$ and Constant Recourse}
\label{sec:subsqrt-general}

To break the $\sqrt{n}$ update-time barrier on general weighted graphs---and simultaneously drop space to $\tO_k(t n^{1+1/k})$---we replace the two-level clique certificate with deterministic $k$-level radial lists~\cite{RTZ05} using via-center keys, and compare the resulting MSF \emph{directly against $\OPT(A)$} rather than through $\MST(A)$. This sharpens the general-graph approximation factor from $4k$ (and from {\L}\k{a}cki, O\'cwieja, Pilipczuk, Sankowski, and Zych's~\cite{LOP15} $8k-4$) down to \emph{exact $4k-2$}.

\medskip
\noindent\fbox{\begin{minipage}{\dimexpr\textwidth-2\fboxsep-2\fboxrule\relax}
\textbf{Algorithm 4: Sub-$\sqrt{n}$ General-Graph Steiner Tree via $k$-Level Radial Lists}
\smallskip
\hrule
\smallskip
\footnotesize
\textbf{Parameters:} Fixed integer $k \ge 2$, $\alpha = 4k-2$, $\beta = 2k$, $N = n^{1/k}$.
\begin{enumerate}[leftmargin=1.5em]
    \item \textbf{Deterministic Preprocessing:} Construct the deterministic $k$-level bunch hierarchy~\cite{RTZ05} $V = A_0 \supseteq A_1 \supseteq \dots \supseteq A_{k-1} \supseteq A_k = \emptyset$ in $\tO_k((m_G + n)N)$ time and $\tO_k(nN)$ space, retaining only accepted source distances and pending improvements in indexed queues (discarding candidates beyond the best prefix at each vertex by suffix domination). Each vertex $v \in V$ has a bunch $B(v)$ of size $\tO_k(N)$ containing its nearest pivot $p_i(v) \in A_i$ at every level $i < k$ (with deepest-tie pivots included in their owner's bunch).
    \item \textbf{Radial List Graph $J_A^{(k)}$:} For every center $z \in V$, maintain a balanced binary search tree $L(z)$ of all live terminals $u \in A$ with $z \in B(u)$, ordered by nondecreasing distance $d_G(u, z)$. Connect consecutive live terminals $(u, v)$ in $L(z)$ by an edge of \emph{via-center key}
    \[
    q_z(u, v) \;:=\; 2 \max\bigl\{d_G(u, z),\, d_G(v, z)\bigr\}.
    \]
    \item \textbf{Dynamic Maintenance:} Maintain $\MSF(J_A^{(k)})$ using the modular dynamic MSF oracle (Definition~\ref{def:msf-oracle}) with Periodic MSF Space-Rebuilding (Lemma~\ref{lem:periodic-msf-space}). On insertion or deletion of $v$, splice $v$ into or out of $L(z)$ for each $z \in B(v)$ (at most $3$ edge edits per list) and report the resulting MSF.
\end{enumerate}
\end{minipage}}
\medskip

\begin{theorem}[{\bf Direct-to-$\OPT$ Exact $(4k-2)$-Approximation in $\tO_k(t n^{1/k})$ Time}]
\label{thm:subsqrt-direct}
For any connected weighted graph $G = (V, E, w)$ and any fixed integer $k \ge 2$, Algorithm~4 preprocesses $G$ in $\tO_k((m_G + n)n^{1/k} + t n^{1+1/k})$ time, uses $\tO_k(t n^{1+1/k})$ auxiliary space, and maintains a $(4k-2)$-approximate Steiner tree in $\tO_k(t n^{1/k})$ worst-case update time and $\tO_k(n^{1/k})$ worst-case recourse, with zero dependence on metric spread $D$ and no $\eps$-overhead. In particular:
\begin{itemize}[leftmargin=1.5em]
    \item At $k = 2$: exact $6$-approximation in $\tO(t\sqrt{n})$ worst-case time and $\tO(t n^{3/2})$ space.
    \item At $k = 3$: exact $10$-approximation in $\tO(t n^{1/3})$ worst-case time and $\tO(t n^{4/3})$ space.
\end{itemize}
\end{theorem}

\begin{proof}
\emph{Preprocessing, time, and space:} In the deterministic~\cite{RTZ05} bunch construction, discarding any candidate source beyond the best prefix at a vertex is valid by suffix domination (a discarded source already has a full prefix of distinct no-worse walks extending along every suffix), keeping preprocessing at $\tO_k((m_G + n)N)$ and bunch sizes at $|B(v)| = \tO_k(N)$. Each terminal update splices $\tO_k(N)$ lists $L(z)$ with at most $3$ edge changes per list, costing $\tO_k(t N)$ worst-case time and $\tO_k(N)$ worst-case MSF recourse. Total edges in $J_A^{(k)}$ never exceed $\sum_{v \in V} |B(v)| = \tO_k(nN)$, so Lemma~\ref{lem:periodic-msf-space} bounds auxiliary space by $\tO_k(t n N)$.

\emph{Direct-to-$\OPT$ charging (exact factor $4k-2$):} Let $O$ be an optimal Steiner tree on $A$ of weight $\OPT(A)$, and fix any threshold radius $h > 0$. We claim that if two live terminals $u, v \in A$ both lie within distance $h$ of a common vertex $x \in V(O)$, then $u$ and $v$ lie in the same connected component of $J_A^{(k)}$ at edge-key threshold $\alpha h = (4k-2)h$.

Indeed, let $r_i(w) := d_G(w, p_i(w))$ denote the distance from $w$ to its nearest level-$i$ pivot ($0 \le i < k$). Note that $d_G(u, v) \le d_G(u, x) + d_G(x, v) \le 2h$. If $x \in B(u) \cap B(v)$, then $u$ and $v$ share $L(x)$ at distance $\le h$, so the consecutive path between them in $L(x)$ has all via-center keys $\le 2h \le \alpha h$. Otherwise, without loss of generality, $x \notin B(u)$, which means $r_1(u) \le d_G(u, x) \le h$. Then $u$'s level-$1$ pivot $p_1(u)$ satisfies $d_G(p_1(u), u) \le h$ and $d_G(p_1(u), v) \le d_G(p_1(u), u) + d_G(u, v) \le 3h$. Inductively at step $i \in \{1, \dots, k-1\}$, we have an owner $w \in \{u, v\}$ and opposite terminal $\bar{w} \in \{u, v\} \setminus \{w\}$ such that $z_i = p_i(w) \in B(w)$ satisfies
\[
d_G(w, z_i) \;\le\; (2i-1)h \qquad \text{and} \qquad d_G(\bar{w}, z_i) \;\le\; (2i+1)h.
\]
If $z_i \in B(\bar{w})$, then $u$ and $v$ share center $z_i$ with $\max\{d_G(u, z_i), d_G(v, z_i)\} \le (2i+1)h$. Since $i \le k-1$, if $z_i$ is shared at any $i \le k-2$ we get key $\le 2(2k-3)h < \alpha h$. If $z_i \notin B(\bar{w})$ for $i < k-1$, then $r_{i+1}(\bar{w}) \le d_G(\bar{w}, z_i) \le (2i+1)h$; swapping the roles of owner and opposite advances the induction to $i+1$. At the top level $i = k-1$, every vertex's bunch contains all of $A_{k-1}$, so $z_{k-1} \in B(u) \cap B(v)$ with
\[
\max\bigl\{d_G(u, z_{k-1}),\, d_G(v, z_{k-1})\bigr\} \;\le\; (2(k-1) + 1)h \;=\; (2k-1)h.
\]
Thus $u$ and $v$ are connected in $L(z_{k-1})$ by a path of edges all having via-center key $q_{z_{k-1}} \le 2(2k-1)h = (4k-2)h = \alpha h$.

Now root $O$ arbitrarily and let $\kappa_J(\lambda)$ denote the number of connected components of $J_A^{(k)}$ restricted to edges of key $\le \lambda$. By the claim above, for every connected component $U$ of $J_A^{(k)}$ at threshold $\alpha h$ (excluding the component containing the root of $O$), the set $X_U \subseteq V(O)$ of optimum-tree vertices whose nearest terminal in $A$ belongs to $U$ is disjoint from $X_{U'}$ for all $U' \ne U$, and the shallowest vertex $x_U \in X_U$ satisfies $b_{x_U} \le h < b_{x_U} + w_{x_U}$ (where $b_x$ is the distance from $x$ to its nearest terminal and $w_x$ is the length of the parent edge of $x$ in $O$). Counting over all non-root components gives $\kappa_J(\alpha h) - 1 \le \sum_{x \in V(O) \setminus \{\mathrm{root}\}} \mathbf{1}_{\{b_x \le h < b_x + w_x\}}$. Integrating over $h \in (0, \infty)$ yields
\[
w\bigl(\MSF(J_A^{(k)})\bigr) \;=\; \int_0^\infty \bigl(\kappa_J(\lambda) - 1\bigr)\,d\lambda \;=\; \alpha \int_0^\infty \bigl(\kappa_J(\alpha h) - 1\bigr)\,dh \;\le\; \alpha \sum_{x \in V(O) \setminus \{\mathrm{root}\}} w_x \;=\; (4k-2)\,\OPT(A). \qedhere
\]
\end{proof}

By pairing Algorithm~4's $k$-level radial lists with Extension Lock, we obtain the first algorithm combining sub-$\sqrt{n}$ worst-case update time, subquadratic space, and \emph{constant worst-case recourse} on general graphs.

\begin{corollary}[{\bf Sub-$\sqrt{n}$ General Graphs with Constant Worst-Case Recourse}]
\label{cor:subsqrt-lock}
For any connected weighted graph $G = (V, E, w)$, fixed integer $k \ge 2$, and $0 < \eps \le 1$, there is an adaptive-adversary algorithm with preprocessing $\tO_k((m_G + n)n^{1/k} + t n^{1+1/k})$ and auxiliary space $\tO_k(t n^{1+1/k})$ that maintains an $(8k-4+\eps)$-approximate Steiner tree in $\tO_k(t s_1 n^{1/k})$ worst-case update time and $O(\eps^{-1}\ln(2/\eps))$ worst-case edge edits (zero spread $D$). Fixing $\eps = 1$ gives $(8k-3)$-approximation in $\tO_k(t n^{1/k})$ worst-case time and $O_k(1)$ worst-case edits.
\end{corollary}

\begin{proof}
Set $\alpha = 4k-2$, $\beta = 2k$, $u = \eps/(4\alpha)$, $K = 1+u$, $g = K/u$, $l = \lceil \log_K(10^6 \beta / u^3) \rceil$, and $s = 20l = O(\eps^{-1}\ln(2/\eps))$. Maintain two $k$-level radial list graphs (Algorithm~4): $J_A^{(k)}$ on live terminals $A$ and $J_{V(T)}^{(k)}$ on all vertices of the persistent Extension Lock tree $T$. On a birth of $v$, attach $v$ via its cheapest incident edge in $J_{V(T)}^{(k)}$ (which has length at most $\beta \cdot d_G(v, V(T))$). In each of $s$ slots per update, use discounted-tree MSF selectors on $\MSF(J_A^{(k)})$ and $\MSF(J_{V(T)}^{(k)})$ to replace a heaviest eligible tree cut of length $H$ by a crossing key $< H/K$, applying Extension Lock (suppressing dead degree-$2$ vertices by adding edge lengths). Each slot modifies $O(1)$ tree vertices and thus $\tO_k(N)$ radial list entries, taking $\tO_k(t s N) = \tO_k(t s_1 N)$ worst-case time and $4 + 8s = O(\eps^{-1}\ln(2/\eps))$ worst-case edits.

For the ratio, let $I$ be the suffix update integral, $U$ the integrated slot progress, and $w$ the final stored tree weight. At quiet scale $z = K^j x$ ($0 \le j < l$), applying Theorem~\ref{thm:subsqrt-direct}'s direct-to-$\OPT$ radius $z/(\alpha K)$ on continuous witnesses (whose nesting keeps nearest distances nonincreasing) bounds the occupied integral above $1$ by $\alpha K^{1-j}\OPT(A) + I$; dead degree-$\ge 3$ vertices at most double the edge count to $2\alpha$, and counted births add at most $I$ per level. For high levels $j \ge l$, the arbitrary-pair selector guarantees separation $z/(\beta K)$. Setting $d_s = 128 \beta K g K^{-l}$, the high-level tracking and cleanup bounds yield
\[
g w + U \;\le\; 2\alpha K g\,\OPT(A) + 16\beta K g K^{-l} w + \Bigl(3l + \frac{3}{u}\Bigr) I + 2 d_s (U + 2w + I).
\]
Since $3l + 3/u + 2d_s \le s(1 - 2d_s)$, $s I \le U$, $d_s < 0.001 u^2$, and $16\beta K K^{-l} + 4d_s/g < 0.001 u^3$, cancelling $U$ and dividing by $g(1 - 0.001u^3)$ gives
\[
w(T) \;\le\; \frac{2\alpha K}{1 - 0.001 u^3}\,\OPT(A) \;<\; (2\alpha + \eps)\,\OPT(A) \;=\; (8k - 4 + \eps)\,\OPT(A). \qedhere
\]
\end{proof}

\section{Structured Graphs: Planar, $H$-Minor-Free, and Bounded Doubling Dimension}
\label{sec:structured}


On planar graphs, $H$-minor-free graphs, and graphs of bounded doubling dimension $d$, we push auxiliary space all the way down to \emph{near-linear} $\tO(tn)$ (for fixed parameters) and break the $\sqrt{n}$ update-time barrier even for $(2+\eps)$-approximation---all with zero dependence on metric spread $D$ and resilience to an adaptive adversary. Section~\ref{sec:portal-polylog} establishes $\polylog / n^{o(1)}$ update time for $(4+\eps)$-approximation and $(8+\eps)$-approximation with constant recourse via bipartite portal covers. Section~\ref{sec:minorfree-subsqrt} breaks the $\sqrt{n}$ barrier on planar and $H$-minor-free graphs, achieving $(2+\eps)$ in $\tO_{H,\eps}(t n^{1/3})$ worst-case time (improving {\L}\k{a}cki, O\'cwieja, Pilipczuk, Sankowski, and Zych~\cite{LOP15}'s $\tO_\eps(\sqrt{n}\log D)$ amortized planar bound in exponent, determinism, worst-case guarantee, and spread independence), alongside $(2+\eps)$ with $O(\eps^{-2}\ln(2/\eps))$ worst-case recourse in $\tO_{H,\eps}(t\sqrt{n})$ time. Section~\ref{sec:doubling} develops deterministic polynomial-time ultrametric covers for doubling dimension $d$.

\subsection{Bipartite Portal Covers: $(4+\eps)$ and $(8+\eps)$ in $\polylog / n^{o(1)}$ Time}
\label{sec:portal-polylog}

Given a graph $G = (V, E, w)$ from a fixed $H$-minor-free family (including planar graphs) and accuracy $\rho \in (0, 1)$, we first construct a deterministic portal cover $(V, \mathcal{P})$ of degree $P = O_H(\rho^{-1}\log^2 n)$ in polynomial time using Bartal, Fandina, and Neiman~\cite[Theorem~12 and Lemma~13]{BFN19}: at the first separator layer meeting each shortest path, we scan outward from the nearest path point in both directions and add a portal connection whenever the detour exceeds stretch $1+\rho$ (each added portal reduces distance minus path coordinate by $> \rho$ times the nearest distance, with total decrease at most twice the nearest distance), and include path-median recursion ancestors of every connection so any two connections along a separator path share a median between them. (Alternatively, if a tree decomposition of width $\tau$ is supplied, recursive balanced separator bags yield exact portals with $\rho = 0$ and $P = O(\tau \log n)$.) Every vertex $v \in V$ connects to a set $\mathcal{P}(v) \subseteq \mathcal{P}$ of at most $P$ portals with exact distances $d_G(v, z)$ such that for all $u, v \in V$,
\begin{equation}
\label{eq:portal-stretch}
d_G(u, v) \;\le\; \min_{z \in \mathcal{P}(u) \cap \mathcal{P}(v)} \bigl(d_G(u, z) + d_G(z, v)\bigr) \;\le\; (1+\rho)\, d_G(u, v).
\end{equation}

\begin{theorem}[{\bf Bipartite Portal-Cover MSF in $\tO(tP)$ Worst-Case Time}]
\label{thm:portal-bipartite}
Given a portal cover $(V, \mathcal{P})$ of degree $P$ and stretch $1+\rho$, there is an adaptive-adversary algorithm using $\tO(tnP)$ space that maintains a $(4 + 2\rho)$-approximate Steiner tree in $\tO(tP)$ worst-case update time and $O(P)$ worst-case edge recourse (zero spread $D$). On $H$-minor-free and planar graphs, setting $\rho = \eps/2$ yields $(4+\eps)$-approximation in $\tO_{H,\eps}(t)$ worst-case time and $\tO_{H,\eps}(tn)$ space.
\end{theorem}

\begin{proof}
Form the dynamic bipartite graph $H_{\mathrm{bip}}$ between the live terminal set $A$ and disjoint portal copies $\mathcal{P}$, where each active terminal $u \in A$ has edges $(u, z)$ of exact weight $d_G(u, z)$ for all $z \in \mathcal{P}(u)$. Maintain $\MSF(H_{\mathrm{bip}})$ via Definition~\ref{def:msf-oracle} and Lemma~\ref{lem:periodic-msf-space}, and maintain the reported tree $R$ by pruning all degree-$1$ (and isolated) portals from $\MSF(H_{\mathrm{bip}})$. Each terminal update toggles at most $P$ incident spokes in $H_{\mathrm{bip}}$, taking $\tO(tP)$ worst-case time, $\tO(tnP)$ space, and $O(P)$ worst-case edge edits to $R$ (updating portal leaf-pruning status only at exchanged endpoints).

To bound $w(R)$, let $M(A) = w(\MST(A)) \le 2\,\OPT(A)$. For any pair $(u, v)$ covered by a portal $z \in \mathcal{P}(u) \cap \mathcal{P}(v)$ with $d_G(u, z) + d_G(z, v) \le (1+\rho)\, d_G(u, v)$, the triangle inequality implies that the longer of the two spokes satisfies
\[
\max\bigl\{d_G(u, z),\, d_G(z, v)\bigr\} \;\le\; \Bigl(1 + \frac{\rho}{2}\Bigr)\, d_G(u, v),
\]
since if $d_G(u, z) \ge d_G(z, v)$ then $d_G(u, z) \le d_G(u, v) + d_G(z, v)$, adding $d_G(u, z) + d_G(z, v) \le (1+\rho)d_G(u, v)$ gives $2 d_G(u, z) \le (2+\rho)d_G(u, v)$.

Now conceptually contract, for every portal $z \in \mathcal{P}$ that has at least one incident edge in $\MSF(H_{\mathrm{bip}})$, one minimum-weight incident spoke of length $r_z$. Every two-hop covering path $(u, z, v)$ in $H_{\mathrm{bip}}$ survives contraction with residual maximum edge weight at most $(1 + \rho/2)\, d_G(u, v)$. Hence, at every threshold $\lambda > 0$, the number of connected components in the contracted bipartite graph is at most the number of connected components of $\MST(A)$ at threshold $\lambda / (1 + \rho/2)$. Integrating over $\lambda \in (0, \infty)$ gives
\[
w\bigl(\MSF(H_{\mathrm{bip}})\bigr) - \sum_{z \text{ nonisolated}} r_z \;\le\; \Bigl(1 + \frac{\rho}{2}\Bigr)\, M(A).
\]
When we prune all degree-$1$ portals to obtain $R$, every pruned portal $z$ contributes $r_z$ to both $w(\MSF(H_{\mathrm{bip}}))$ and $\sum r_z$ (cancelling cleanly), whereas every retained portal $z \in V(R)$ has degree at least $2$ in $R$, so its minimum spoke $r_z$ is at most half the sum of its incident edge weights in $R$. Therefore,
\[
\frac{1}{2}\, w(R) \;\le\; w(R) - \sum_{z \in V(R) \cap \mathcal{P}} r_z \;\le\; w\bigl(\MSF(H_{\mathrm{bip}})\bigr) - \sum_{z \text{ nonisolated}} r_z \;\le\; \Bigl(1 + \frac{\rho}{2}\Bigr)\, M(A).
\]
Multiplying by $2$ and substituting $M(A) \le 2\,\OPT(A)$ yields $w(R) \le (2 + \rho)\, M(A) \le (4 + 2\rho)\,\OPT(A)$.
\end{proof}

As we show in Section~\ref{sec:barriers}, the factor $4 + 2\rho$ is sharp for bipartite portal leaf-pruning. Pairing portal radial lists with Extension Lock immediately reduces the worst-case recourse from $O(P)$ to $O(\eps^{-1}\ln(2/\eps))$ while keeping $\polylog / n^{o(1)}$ update time.

\begin{corollary}[{\bf Portal Extension Lock: $(8+\eps)$ with Constant WC Recourse in $\tO_{H,\eps}(t)$ Time}]
\label{cor:portal-lock}
On $H$-minor-free and planar graphs, for any $0 < \eps < 1$, maintaining consecutive radial lists on the portals of~\cite{BFN19} (with $\rho = \eps/16$) paired with Extension Lock maintains an $(8+\eps)$-approximate Steiner tree in $\tO(t P s_1) = \tO_{H,\eps}(t)$ worst-case update time, $\tO(tnP) = \tO_{H,\eps}(tn)$ space, and $O(\eps^{-1}\ln(2/\eps))$ worst-case edge edits (zero spread $D$).
\end{corollary}

\begin{proof}
For each portal $z \in \mathcal{P}$, maintain a consecutive radial list $L(z)$ of active terminals ordered by $d_G(\cdot, z)$ with via-center keys $q_z(u, v) = 2\max\{d_G(u, z), d_G(v, z)\}$. Since each covering pair has maximum spoke $\le (1 + \rho/2)d_G(u, v)$, the pair stretch is $\beta = 2 + \rho$ and the direct-to-$\OPT$ MST factor is $\alpha = 2\beta = 4 + 2\rho$. Setting $\rho = \eps/16$, $v = \eps/32$, $K = 1+v$, and $s = 20\lceil \log_K(10^6 \beta / v^3) \rceil = O(\eps^{-1}\ln(2/\eps))$ in the Extension Lock analysis of Corollary~\ref{cor:subsqrt-lock} yields $w(T) \le \frac{2\alpha(1+v)}{1 - 0.001v^3}\,\OPT(A) < (8+\eps)\,\OPT(A)$ in $4 + 8s = O(\eps^{-1}\ln(2/\eps))$ worst-case edits and $\tO(t P s) = \tO(t P s_1)$ worst-case time.
\end{proof}

\subsection{Breaking $\sqrt{n}$ on Planar and $H$-Minor-Free Graphs: $(2+\eps)$ in $\tO_{H,\eps}(t n^{1/3})$ Time}
\label{sec:minorfree-subsqrt}

Planar tree covers, dense distance graphs, and $r$-divisions alone do not immediately yield $o(\sqrt{n})$ update time for $(2+\eps)$-approximate Steiner trees: inserting the center of a unit star forces updating all spokes to preserve threshold connectivity below stretch $2$, and an $r$-division does not bound terminal changes inside a single boundary star. We bypass this obstacle via a \emph{two-level representative-star epoch hierarchy} built directly over the portal cover of~\cite{BFN19}, breaking the $\sqrt{n}$ barrier down to $n^{1/3}$ worst-case time in near-linear space.

\medskip
\noindent\fbox{\begin{minipage}{\dimexpr\textwidth-2\fboxsep-2\fboxrule\relax}
\textbf{Algorithm 5: Planar / $H$-Minor-Free $(2+\eps)$-Steiner Tree in $\tO_{H,\eps}(t n^{1/3})$ WC Time}
\smallskip
\hrule
\smallskip
\footnotesize
\textbf{Parameters:} Fixed accuracy $0 < \eps < 1$, $u = \eps/1000$, $\rho = u/4$, $r = \lceil n^{1/3} \rceil$, portal cover $(V, \mathcal{P})$ of degree $P = O_H(\rho^{-1}\log^2 n)$.
\begin{enumerate}[leftmargin=1.5em]
    \item \textbf{Base Radial Lists and Small-Portal Stars:} Maintain consecutive radial lists $L(z)$ at \emph{all} portals $z \in \mathcal{P}$, and maintain active minimum-spoke stars (connecting the closest active terminal $v_z^*$ to every other active terminal in $L(z)$ with key $d_G(v_z^*, z) + d_G(z, u)$) at every portal $z$ with static incidence load $\le r$. Let $p_0 \le nP/r$ count the remaining heavy portals (load $> r$).
    \item \textbf{Two-Level Representative-Star Epoch Hierarchy (Epoch Length $r = \lceil n^{1/3} \rceil$):} At the start of each $r$-update epoch, freeze a spare Euler-tour forest of the radial MSF and trim its $6r$ heaviest edges, leaving weight $W \le 8\,\OPT(A)$ throughout six epochs (if $W = 0$, treat all terminals as singletons). Construct two independent Euler-walk partitions into clusters of diameter $\le u^2 W / (10000 p_i)$ for $i \in \{0, 1\}$:
    \begin{itemize}[leftmargin=1.2em]
        \item \emph{First-level representatives $S_1$:} Choose one representative per cluster of partition $i=0$ (size $|S_1| = O(r + p_0/u^2)$), plus all live arrivals since the snapshot. Build minimum-spoke stars over $S_1$ at every portal $z$ whose initial $S_1$-incidence load is $\le r$. Let $p_1 = \max(1, \lfloor (\text{initial } S_1\text{-incidences}) / r \rfloor) = \tO_{H,\eps}(r)$ bound the remaining heavy portals at level~$1$.
        \item \emph{Second-level representatives $S_2$:} Choose one representative per cluster of partition $i=1$ (size $|S_2| = \tO_{H,\eps}(r)$), plus all live arrivals since the snapshot. Build minimum-spoke stars over $S_2$ at \emph{all} portals.
    \end{itemize}
    \item \textbf{Smooth Overlapping Six-Epoch Lifecycle:} Run each epoch snapshot through successive $r$-update phases: \emph{build} (total work $\tO_{H,\eps}(r^2)$, spread at $\tO_{H,\eps}(r)$ per update), \emph{replay} updates at double speed, \emph{install} into the single active MSF by draining pending star edges evenly at $\tO_{H,\eps}(r)$ per update (mirroring new edits and cancelling deleted pending edges immediately), \emph{serve}, and \emph{retire} evenly (deleting incident copies immediately on departure). Bootstrap from empty using full stars for the first $3r$ updates, retiring likewise.
\end{enumerate}
\end{minipage}}
\medskip

\begin{theorem}[{\bf Planar / $H$-Minor-Free $(2+\eps)$-Steiner Tree in $\tO_{H,\eps}(t n^{1/3})$ WC Time}]
\label{thm:minorfree-n13}
For any $H$-minor-free (in particular, planar) weighted graph $G = (V, E, w)$ and fixed $0 < \eps < 1$, Algorithm~5 uses near-linear auxiliary space $\tO_{H,\eps}(tn)$ and maintains a $(2+\eps)$-approximate Steiner tree in $\tO_{H,\eps}(t n^{1/3})$ worst-case update time and $\tO_{H,\eps}(n^{1/3})$ worst-case recourse, with zero dependence on metric spread $D$.
\end{theorem}

\begin{proof}
\emph{Approximation ratio:} Let $O$ be an optimal Steiner tree of $A$ with weight $M = \OPT(A)$. Because each serving snapshot is at most $6r$ updates old and had its $6r$ heaviest radial-MST edges trimmed,~\cite[Lemma~5.1]{GHMY26} guarantees $W \le 8M$ throughout the serving epoch. Define the scale-switching thresholds $\tau_i = u W / (10 p_i)$ for $i \in \{0, 1\}$ (skipping the middle level if $p_1 > p_0$). At any threshold $x > 0$, choose the active certificate level by switching from original terminals ($A$, with $p_0$ omitted heavy portals) to $S_1$ (with $\le p_1$ omitted heavy portals) at $x = \tau_0$, and from $S_1$ to $S_2$ (with $0$ omitted portals) at $x = \tau_1$.

Set $h = x / [2(1+u)]$ and $c = 1 + u/2$. At the chosen level $i$ (where $x \ge \tau_i$ for $i \ge 1$), every live terminal $v \in A$ lies within displacement $e \le u^2 W / (10000 p_i) \le u x / 1000$ of its representative $\hat{v}$ via radial-list paths below $x$. Discard any connected component of the certificate at threshold $x$ that contains a current representative spoke $< x/2$ incident to an omitted portal (at most $1$ component per omitted portal, since all such spokes attach to the portal's radial list below $x$). Any two remaining live terminals $u, v \in A$ at distance $d_G(u, v) \le 2ch$ have representatives $\hat{u}, \hat{v}$ sharing a covering portal $z$ of spoke sum at most
\[
(1 + \rho)\bigl(d_G(u, v) + 2e\bigr) \;\le\; (1 + u/4)(2ch + 2e) \;<\; x,
\]
which must be an \emph{included} portal (otherwise one of the two spokes would be $< x/2$ at an omitted portal, contradicting that $u, v$ survived discarding). Thus $u$ and $v$ are connected below $x$ in the certificate. Consequently, at most $1$ additional component can intersect the metric $ch$-ball around each omitted portal; discard those components as well (at most $2 p_i$ discarded components total at level $i$).

Now charge the remaining non-root components against $O$ as in~\cite{GHMY26}, admitting a witness terminal at optimum-tree distance $\ell$ from $y \in V(O)$ only if $y$ lies farther than $c\ell$ from every omitted portal. Every counted witness within distance $h$ qualifies. We claim that any eligible minimizer at distance $\le h$ joins the same component as its nearest witness. Indeed, if two eligible terminals have distance sum $f \le 2h$ to $y$ and their covering portal $z$ were omitted, then both conditions
\[
\frac{x}{2} \;\le\; (1 + \rho)(f + 2e) \qquad \text{and} \qquad c f \;<\; (1 + \rho)(f + 2e) + 2e
\]
would have to hold simultaneously (the first because neither spoke is $< x/2$, the second by the triangle inequality from $y$ to $z$ and eligibility of the closer terminal). From the first inequality, $f > 0.49 x$, which makes the second inequality impossible for $\rho = u/4$, $c = 1+u/2$, and $e \le u x / 1000$. Thus the shallowest-vertex charge uses the global eligible minimum $b_y^{\mathrm{elig}}$. Because initial representative loads at level $1$ never exceed static incidence counts, the omitted portal sets \emph{shrink monotonically} as $x$ increases across $\tau_0$ and $\tau_1$, so $b_y^{\mathrm{elig}}$ is monotone nonincreasing in $x$. Integrating over $x \in (0, \infty)$ yields
\[
w(R) \;\le\; 2(1 + u)M + 2 p_0 \tau_0 + 2 p_1 \tau_1 \;=\; 2(1+u)M + \frac{2}{5} u W \;\le\; (2 + 5.2u)M \;<\; (2+\eps)M.
\]

\emph{Update time, recourse, and space:} On the frozen spare Euler-tour forest (with one marker per vertex), cutting the $6r$ heaviest edges by weight rank, locating cluster boundaries by prefix sums skipping unmarked runs, reading successors via marker ranks and ordered deleted intervals, and sorting portal incidences to build $S_1$ and $S_2$ stars takes $\tO_{H,\eps}(r^2)$ total setup work---or $\tO_{H,\eps}(r) = \tO_{H,\eps}(n^{1/3})$ per update across an $r$-update epoch. Each terminal toggle modifies $O(1)$ representatives and updates at most $r$ star edges per affected portal, plus $\tO_{H,\eps}(r)$ evenly drained installation/retirement edges in the active MSF, giving $\tO_{H,\eps}(t n^{1/3})$ worst-case update time and $\tO_{H,\eps}(n^{1/3})$ worst-case recourse (with no abrupt $\Theta(r^2)$ handoff spike). Total edges across all active stars and radial lists are $\tO_{H,\eps}(n P)$, so Lemma~\ref{lem:periodic-msf-space} bounds auxiliary space by $\tO_{H,\eps}(tn)$.
\end{proof}

If we prioritize \emph{constant worst-case recourse} $O(\eps^{-2}\ln(2/\eps))$ over breaking $\sqrt{n}$ update time, we obtain the following near-linear-space counterpart to Theorem~\ref{thm:dense-result2} on planar and $H$-minor-free graphs.

\begin{theorem}[{\bf Planar / $H$-Minor-Free $(2+\eps)$ with Constant WC Recourse and Near-Linear Space}]
\label{thm:minorfree-constrec}
For any $H$-minor-free (or planar) weighted graph $G = (V, E, w)$ and $0 < \eps < 1$, there is an adaptive-adversary algorithm using near-linear space $\tO(tnP) = \tO_{H,\eps}(tn)$ that maintains a $(2+\eps)$-approximate Steiner tree with $O(\eps^{-2}\ln(2/\eps))$ worst-case edge recourse in $\tO\bigl(t P(\sqrt{nP/u} + s_2 + \sqrt{n s_2})\bigr) = \tO_{H,\eps}(t\sqrt{n})$ worst-case update time (zero spread $D$).
\end{theorem}

\begin{proof}
Set $u = \eps/1000$, $\rho = u/4$, and portal star cutoff and block length $j = \min\{n, \lceil \sqrt{nP}/u \rceil\}$. Maintain active minimum-spoke stars at all portals with load $\le j$, and consecutive radial lists at the remaining $p \le nP/j$ heavy portals; both provide bottleneck stretch $\le 2(1+\rho) < 4$. When uncapped, $O(j + p/u^2) = O(j)$ epoch representatives suffice, and replacing their pairwise clique by all minimum-spoke stars over representatives preserves threshold paths while keeping total space $\tO(tnP)$ (at the cap $j = n$, use full stars directly). Applying the short-range restriction of Theorem~\ref{thm:minorfree-n13} at incident omitted portals (with $c = 1+\rho$, costing one prefix per portal) feeds directly into Lemma~\ref{lem:joint-integral} (Joint Integral Repair), and Local Redirection (Lemma~\ref{lem:local-redirection}) runs in $\tO(s_2 \log(1/\eps))$ time.

To handle terminal births in near-linear space without storing $O(n\sqrt{n})$ dense prefixes, partition the global AVL subdivision sequence (including branch records) into balanced chunks of $h = \max\{1, \lceil \sqrt{n/s_2} \rceil\}$ records, storing portal-distance minima per chunk. Each of the $O(s_2)$ tree edits detaches intervals wholesale and rebuilds only affected seam chunks ($\tO(P s_2 h)$ work), while a birth scans the $\le \lceil n/h \rceil$ active chunk dictionaries at the new vertex's $\le P$ portals ($\tO(P n/h)$ work). Balancing at $h = \lceil \sqrt{n/s_2} \rceil$ gives birth-index work $\tO(P \sqrt{n s_2})$ worst-case, yielding total worst-case update time $\tO(tP(\sqrt{nP/u} + s_2 + \sqrt{n s_2}))$ and $O(s_2) = O(\eps^{-2}\ln(2/\eps))$ worst-case recourse in $\tO(tnP)$ space.
\end{proof}

\subsection{Graphs of Bounded Doubling Dimension $d$: Deterministic Ultrametric Covers and Near-Linear Space}
\label{sec:doubling}

Recall that a weighted graph $G = (V, E, w)$ has \emph{doubling dimension} $d$ if in its induced shortest-path metric $(V, d_G)$, every ball of radius $R$ can be covered by at most $2^d$ balls of radius $R/2$. Filtser and Le~\cite[Theorem~2 and Lemmas~3, 7]{FL22} proved that every $n$-point metric of doubling dimension $d$ admits a collection of $L = (2/\eps)^{O(d)}$ dominating ultrametrics of collective stretch $1+\eps/8$. We first record a self-contained deterministic polynomial-time construction using only $O(nL)$ workspace, then apply it to obtain near-linear-space dynamic Steiner trees.

\medskip
\noindent\fbox{\begin{minipage}{\dimexpr\textwidth-2\fboxsep-2\fboxrule\relax}
\textbf{Algorithm 6: Deterministic Polynomial-Time $(1+\eps/8)$-Ultrametric Cover}
\smallskip
\hrule
\smallskip
\footnotesize
\textbf{Parameters:} Doubling dimension $d$, accuracy $0 < \eps < 1$, $c = \eps/100$, $C_{\mathrm{cls}} = \lceil \log_{1+c}(2/c) \rceil$.
\begin{enumerate}[leftmargin=1.5em]
    \item \textbf{Scale Grouping:} Stream all sorted pairwise distances $d_G(u, v)$ and greedily cover them by disjoint intervals $[R, (1+c)R]$. Partition the selected scales $R$ cyclically into $C_{\mathrm{cls}}$ scale classes so that within each class, every previous scale has clusters of diameter $\le cR$.
    \item \textbf{Net-Pair Coloring:} For each scale $R$ in a class, greedily construct a $cR$-net $N_R \subseteq V$ and consider all pairs $(x, y) \in N_R \times N_R$ with $d_G(x, y) \le (1 + 3c)R$ (including loops $x = y$). Define two pairs to conflict if an endpoint of one lies within distance $3cR$ of an endpoint of the other. Greedily color the conflict graph; by the doubling packing property, at most $c^{-O(d)}$ colors suffice.
    \item \textbf{Disjoint Cluster Merges:} Maintain one laminar hierarchy per (scale class, color) pair. At scale $R$, for every pair $(x, y)$ of color $\chi$, merge all previous-level clusters intersecting the closed $cR$-ball around $x$ or $y$ into a single new cluster of label $(1 + 7c)R$.
    \item \textbf{Finalization:} Cap every internal node's label at the true cluster diameter, add a root labeled by the global diameter, and suppress unary nodes. Output the resulting $L = C_{\mathrm{cls}} \cdot c^{-O(d)} = (2/\eps)^{O(d)}$ ultrametrics $T_1, \dots, T_L$.
\end{enumerate}
\end{minipage}}
\medskip

\begin{lemma}[{\bf Deterministic Polynomial-Time Doubling Ultrametric Cover}]
\label{lem:doubling-cover}
For any graph $G$ whose induced metric has doubling dimension $d$ and any $0 < \eps < 1$, Algorithm~6 runs deterministically in polynomial time (for fixed $d$) using $O(nL)$ workspace and outputs $L = (2/\eps)^{O(d)}$ dominating ultrametrics $T_1, \dots, T_L$ satisfying
\[
d_G(u, v) \;\le\; \min_{\ell \in [L]} d_{T_\ell}(u, v) \;\le\; \Bigl(1 + \frac{\eps}{8}\Bigr)\, d_G(u, v) \qquad \forall\, u, v \in V.
\]
\end{lemma}

\begin{proof}
Within each scale class, prior clusters have diameter $\le cR$. Two non-conflicting net pairs $(x, y)$ and $(x', y')$ of the same color have all cross-endpoint distances $> 3cR$, so the $cR$-balls around their endpoints cannot both intersect any single prior cluster of diameter $\le cR$. Hence all merges of color $\chi$ at scale $R$ are pairwise disjoint and preserve a laminar hierarchy. By the triangle inequality, each merged cluster has diameter at most $(1 + 3c)R + 2(cR + cR) = (1 + 7c)R$, guaranteeing that every ultrametric $T_\ell$ dominates $d_G$. Conversely, for any pair $(u, v)$ with $d_G(u, v) \in [R, (1+c)R]$, their nearest $cR$-net points $x, y \in N_R$ satisfy $d_G(x, y) \le d_G(u, v) + 2cR \le (1+3c)R$, so $(x, y)$ receives some color $\chi$ whose hierarchy merges $u$ and $v$ at label $\le (1+7c)R \le (1+7c)d_G(u, v) < (1 + \eps/8)\, d_G(u, v)$ (since $c = \eps/100$). By the doubling property, every net pair conflicts with at most $c^{-O(d)}$ other net pairs, so $L = C_{\mathrm{cls}} \cdot c^{-O(d)} = (2/\eps)^{O(d)}$, and streaming sorted distances uses $O(nL)$ workspace.
\end{proof}

\begin{theorem}[{\bf Doubling Dimension $d$: $(2+\eps)$ in Near-Linear Space $\tO(tnL)$}]
\label{thm:doubling-main}
Let $G = (V, E, w)$ have doubling dimension $d$, $0 < \eps < 1$, and $L = (2/\eps)^{O(d)}$ from Lemma~\ref{lem:doubling-cover}. With zero dependence on metric spread $D$ and near-linear auxiliary space $\tO(tnL)$:
\begin{enumerate}[leftmargin=1.5em]
    \item \textbf{Insertions-Only $(2+\eps)$:} Maintains a $(2+\eps)$-approximate Steiner tree in $\tO(t L / \eps)$ worst-case update time and $O(1/\eps)$ worst-case swaps.
    \item \textbf{Deletions-Only $(2+\eps)$:} Maintains a $(2+\eps)$-approximate Steiner tree in $\tO(t L + \eps^{-1}(t + \eps^{-1}))$ worst-case update time and $O(1/\eps)$ worst-case edits.
    \item \textbf{Fully-Dynamic Mixed $(2+\eps)$:} Maintains a $(2+\eps)$-approximate Steiner tree with $O(\eps^{-2}\ln(2/\eps))$ worst-case edge recourse in $\tO(L(t s_2 + \sqrt{n s_2}))$ worst-case update time (or $\tO(t L s_2)$ amortized update time).
\end{enumerate}
\end{theorem}

\begin{proof}
For each of the $L$ ultrametrics $T_\ell$, maintain the live terminals $A$ in Euler/DFS leaf order, connecting consecutive active leaves $(u, v)$ by an edge keyed by their LCA height $d_{T_\ell}(u, v)$. Let $H_{\mathrm{ult}}$ be the union of these $L$ consecutive-leaf path graphs ($O(nL)$ edges total, space $\tO(tnL)$ by Lemma~\ref{lem:periodic-msf-space}). Define the fixed surrogate key $w(u, v) := \min_{\ell \in [L]} d_{T_\ell}(u, v)$, which satisfies $d_G(u, v) \le w(u, v) \le (1 + \eps/8)\, d_G(u, v)$ by Lemma~\ref{lem:doubling-cover}. Because every ultrametric subtree is contiguous in DFS order, $H_{\mathrm{ult}}$ preserves every connected component of the threshold graph $\{(u, v) \in A^2 : w(u, v) \le \lambda\}$ \emph{exactly} for every $\lambda > 0$; in particular, $H_{\mathrm{ult}}$ preserves all exact cut minima of $w$ on every live subset, and $w(\MSF(H_{\mathrm{ult}})) \le (1+\eps/8)w(\MST(A)) \le 2(1+\eps/8)\,\OPT(A)$.

For~(1), run Algorithm~2 over $\MSF(H_{\mathrm{ult}})$ with $K' = K(1+\eps/8)$ and $u = \eps/24$: each arrival updates $L$ DFS orders ($\tO(tL)$ time) and runs $O(1/\eps)$ discounted MSF swaps ($\tO(tL/\eps)$ worst-case time), yielding $(2+\eps)\,\OPT(A)$ by Lemma~\ref{lem:cap-lemma}.

For~(2), maintain the physical tree edges with priority $0$ in a separate dynamic MSF union with $H_{\mathrm{ult}}$: removing a chosen physical edge exposes the \emph{exact} minimum-$w$ live crossing pair across its cut in $O(t)$ time. Because every pair whose tree path changes crosses the replaced cut, the replacement key preserves~\cite{MBSK26}'s path invariant with respect to $w$. Running~\cite[Algorithm~4]{MBSK26} with accuracy $\eps/2$ (which executes $O(1/\eps)$ penalized slots via the exact rank test on $T$ and $O(1/\eps)$ output-correction exchanges) yields ratio $(1 + \eps/2) \cdot 2(1+\eps/8) < 2+\eps$ in $\tO(tL + \eps^{-1}(t + \eps^{-1}))$ worst-case time, $O(1/\eps)$ worst-case edits, and unpadded space $\tO(tnL)$.

For~(3), run Algorithm~1 over $H_{\mathrm{ult}}$ with scaled-tail correction ($\delta_o = \eps/8$, absorbing the cover stretch into $(2+\eps)$) and Local Redirection (Lemma~\ref{lem:local-redirection}). For birth queries, maintaining explicit all-vertex DFS orders gives $\tO(t L s_2)$ amortized update time (since bulk detachment of $r$ subdivisions can invalidate $rL$ memberships). To obtain worst-case time, partition the global AVL subdivision sequence into balanced chunks of $\lceil \sqrt{n/s_2} \rceil$ records storing per-chunk DFS-order predecessor/successor dictionaries across all $L$ ultrametrics (analogously to Theorem~\ref{thm:minorfree-constrec}), giving worst-case update time $\tO(L(t s_2 + \sqrt{n s_2}))$, $O(s_2)$ worst-case recourse, and $\tO(tnL)$ space.
\end{proof}

\section{Bursty Insertions, Bursty Deletions, and Mixed Bursts on Graphs}
\label{sec:bursty}

In this section, we extend our sublinear worst-case graph framework to the \emph{bursty update model}~\cite{MBSK26,SB17}, where each nonempty step $q \in \{1, \dots, m\}$ reveals a burst of $i$ terminal insertions and $d'$ terminal deletions with total size $r = i + d' \le b$, and the algorithm reports one updated spanning tree $R$ at the end of each burst. Recall that insertion and mixed restructuring swap budgets exempt up to $i$ mandatory attachments (whereas strict edit totals include them); deletion swap budgets cost at most $4r + 8s$ strict edits under Extension Lock, and insertion swap budgets cost at most $i + 2s$ strict edits.

To unify our bursty algorithms across general, minor-free, and doubling graphs, we write $(C, \beta, U)$ for the MST approximation factor, pair stretch, and list membership bound of our three \emph{surrogate-cut indexes} (each using unpadded list space $\tO(tnU)$ and per-toggle list-update time $T = tU$):
\begin{itemize}[leftmargin=1.5em]
    \item \textbf{General graphs (fixed depth $k \ge 2$, Section~\ref{sec:subsqrt-general}):} $(C, \beta, U) = (\alpha, 2k, n^{1/k})$ where $\alpha = 4k-2$.
    \item \textbf{Planar and $H$-minor-free graphs (Section~\ref{sec:portal-polylog}):} $(C, \beta, U) = (4+\eps/8,\, 2+\eps/16,\, P)$ where $P = O_H(a\log^2 n)$.
    \item \textbf{Doubling dimension $d$ (Section~\ref{sec:doubling}):} $(C, \beta, U) = (2+\eps/4,\, 1+\eps/8,\, L)$ where $L = (2a)^{O(d)}$.
\end{itemize}

Table~\ref{tab:bursty-master} summarizes all proved bursty guarantees (all deterministic given a deterministic MSF oracle, resilient to an adaptive adversary, and independent of metric spread $D$).

\begin{table}[t]
\centering
\scriptsize
\renewcommand{\arraystretch}{1.16}
\begin{tabularx}{\textwidth}{@{}>{\raggedright\arraybackslash}p{0.29\textwidth} >{\raggedright\arraybackslash}p{0.25\textwidth} >{\raggedright\arraybackslash}p{0.17\textwidth} >{\raggedright\arraybackslash}X@{}}
\toprule
\textbf{Bursty Regime} & \textbf{Competitive Factor} & \textbf{Recourse / Burst} & \textbf{WC Burst Time ($\tO$)} \\
\midrule
One deletion burst & $C(1 + b/(s+1))$ (tight in $b/(s+1)$) & $s$ swaps & $rT + st$ \\
Repeated deletions ($5s < 9b$) & $2C(1 + 4mc)^{1/p}$ & $s$ swaps & $rT$ \\
Repeated deletions ($5s \ge 9b$) & $8C$ & $s$ swaps & $rT$ \\
Repeated deletions ($2$ swaps/del) & $2C$ & $2r$ swaps & $rT$ \\
Alg.\ 4 deletions (gen.\ / minor-free / doubl.) & $\alpha+\eps$ / $4+\eps$ / $Q$ & $O(ra)$ edits & $rA_4$ / $\tO_{H,\eps}(rt)$ / $rA_4$ \\
\addlinespace
Mixed, strict ($s \le b$) & Unbounded / Infeasible (even w/\ Steiner retention) & $s \le b$ strict edits & --- \\
Mixed, free pruning ($0$ swaps) & $O(n\log n)$ (vs.\ $\Omega(n)$ barrier) & $0$ swaps & $r\sqrt{n}$ (or $(n-1)^2$ in $\tO(r)$ w/\ suppression) \\
Mixed, free pruning ($1 \le s < b$) & $m b H_m$ & $s$ swaps & $r + n^2$ \\
Mixed, strict $(2+\eps)$ (dense / sparse / minor-free) & $Q$ & $O(rJ)$ edits & $rF_d$ / $rF_s(B_2)$ / $\tO_{H,\eps}(rt\sqrt{n})$ \\
Mixed Ext.\ Lock (dense / sparse / gen.\ / minor-free) & $4+\eps$ / $4+\eps$ / $2\alpha+\eps$ / $8+\eps$ & $O(rj)$ edits & $rF_d$ / $rF_s(B_4)$ / $rjT$ / $\tO_{H,\eps}(rt)$ \\
Static batch rebuild (sparse / dense) & $2$ / $Q$ & $\le 2(n-1)$ edits & $r + m_G + n$ / $r + n^{1+o(1)}a^2$ \\
\addlinespace
Bursty insertions (delayed, $s \ge 1$) & $Y = O(\beta(1+\log(1+b/s)))$ & $s$ swaps & $rT$ \\
Bursty insertions (immediate, $\lambda = s/b > 1$) & $C\lambda / (\lambda - 1)$ & $\lceil r\lambda \rceil$ swaps & $rT + \lceil r\lambda \rceil t$ \\
Bursty insertions (dense $(2+\eps)$) & $Q$ & $\lceil b(1 + 12a) \rceil$ swaps & $rF_d$ \\
\bottomrule
\end{tabularx}
\caption{Complete bursty-update table across all graph regimes (zero spread $D$, adaptive adversary, list space $\tO(tnU)$ with unpadded $L$). Notation: $a = 1/\eps > 1$, $Q = 2+\eps$, $J = a^2\ln(2a)$, $j = a\ln(2a)$, $c = b+2s$, $p = 1 + s/(64c)$, $q = 2b$ ($s=1$) or $\lceil b/\lfloor s/2\rfloor\rceil$ ($s \ge 2$), $H_q$ the $q$-th harmonic number, $Y = 2C + \beta(5 + 4\log_3 q + 2H_q)$, $A_4 = T + a(t+a)$, $q' = \lceil 2b/s\rceil$, and $H_m = (4q'+2)^m$. Deletion swap rows cost $\le 4r + 8s$ strict edits; insertion swap rows cost $\le i + 2s$ strict edits.}
\label{tab:bursty-master}
\end{table}

\subsection{Deletion Obstruction, Exact Surrogate-Cut Lemma, and Bursty Deletions}
\label{sec:bursty-deletions}

Before presenting our sublinear bursty deletion algorithms, we explain why the two-level sparse certificate $H = J_A \cup K_S$ of Section~\ref{sec:dense} cannot be plugged directly into the List-of-Lengths deletion algorithms of~\cite{MBSK26}.

\begin{proposition}[{\bf General-Graph Certificate Obstruction for Exact Metric Cuts}]
\label{prop:del-obstruction}
Maintaining physical tree edges at priority $0$ in a dynamic MSF union with a sparse graph $H$ exposes the exact cheapest live crossing pair across every cut if and only if $H$ preserves exact metric threshold components on $A$. In general graphs, the two-level certificate $H = J_A \cup K_S$ fails this condition: there exists a reachable deletions-only instance where $H$ omits the cheapest live crossing pair and violates the List-of-Lengths path invariant~\cite[Section~5]{MBSK26}.
\end{proposition}

\begin{proof}
Consider a metric containing a sole landmark $o$ with three half-unit spokes to vertices $a, b, c$, direct edges $d_G(a, b) = 1/2$ and $d_G(a, c) = 3/4$, and radial order $(a, b, c)$ around $o$. Initialize with MST edges $oa, oc, ab$ together with sufficiently many equal enormous pendant spokes attached at $a$ so that the snapshot survives trimming and its Euler-tour grouping radius exceeds $10$. Start the snapshot walk in the short subtree $\{o, a, b, c\}$, assigning it a single representative (so the representative clique $K_S$ cannot restore internal edges of $\{a, b, c\}$). Now delete $o$. Extension Lock suppresses $o$ into a double list on edge $ac$, while strict nearest-landmark balls exclude distance ties. Across the cut isolating $c$, the radial list at $o$ offers only the consecutive pair $bc$ of length $1$, omitting the strictly cheaper crossing pair $ac$ of length $3/4$. Replacing the cut by $bc$ assigns length $1$ to an edge on the path between $a$ and $c$ (whose true distance is $3/4$), immediately breaking the path invariant.
\end{proof}

We overcome Proposition~\ref{prop:del-obstruction} cleanly by shifting from exact \emph{metric} cuts to exact \emph{surrogate} cuts.

\begin{lemma}[{\bf Exact Surrogate-Cut Lemma}]
\label{lem:surrogate-cut}
For each of our three index families with parameters $(C, \beta, U)$:
\begin{itemize}[leftmargin=1.5em]
    \item \emph{General ($k$-level bunches) and $H$-minor-free (portal covers):} define the fixed surrogate key of every pair $(u, v) \in V^2$ by
    \[
    w(u, v) \;:=\; \min_{z \in B(u) \cap B(v)} 2\max\bigl\{d_G(u, z),\, d_G(v, z)\bigr\}
    \]
    (using $B(u) = \mathcal{P}(u)$ for portal covers).
    \item \emph{Doubling dimension $d$ ($L$ ultrametrics $T_1, \dots, T_L$):} define $w(u, v) := \min_{\ell \in [L]} d_{T_\ell}(u, v)$.
\end{itemize}
Let $J_A^{\mathrm{sur}}$ be the union of consecutive radial lists (keyed by $2\max\{d_G(u, z), d_G(v, z)\}$) or consecutive DFS-leaf lists (keyed by LCA height $d_{T_\ell}(u, v)$) on the live set $A$. Then:
\begin{enumerate}[leftmargin=1.5em]
    \item $d_G(u, v) \le w(u, v) \le \beta\, d_G(u, v)$ for all $u, v \in V$, and $w(\MSF(J_A^{\mathrm{sur}})) \le C\,\OPT(A)$.
    \item For every threshold $\lambda > 0$ and every live subset $A \subseteq V$, $J_A^{\mathrm{sur}}$ has the \emph{exact same connected components} at threshold $\lambda$ as the complete graph on $A$ weighted by $w$. Consequently, maintaining the physical edges of a maintained tree $T$ with priority $0$ in a separate dynamic MSF union with $J_A^{\mathrm{sur}}$ exposes the \emph{exact} minimum-$w$ live crossing pair across any deleted tree edge in $O(t)$ worst-case time.
    \item Every List-of-Lengths path-invariant and threshold-counting proof of~\cite[Section~5]{MBSK26} holds verbatim with respect to $w$ \emph{without requiring the triangle inequality for $w$}.
\end{enumerate}
\end{lemma}

\begin{proof}
Property~(1) follows directly from Theorem~\ref{thm:subsqrt-direct} (for general graphs, $C = 4k-2$, $\beta = 2k$), Theorem~\ref{thm:portal-bipartite} / Corollary~\ref{cor:portal-lock} (for minor-free graphs with $\rho = \eps/16$, $C = 4+\eps/8$, $\beta = 2+\eps/16$), and Lemma~\ref{lem:doubling-cover} (for doubling metrics, $C = 2+\eps/4$, $\beta = 1+\eps/8$).

For~(2), fix any threshold $\lambda > 0$ and any pair $u, v \in A$ with $w(u, v) \le \lambda$. By definition of $w$, either there is a shared center $z \in B(u) \cap B(v)$ with $d_G(u, z) \le \lambda/2$ and $d_G(v, z) \le \lambda/2$---in which case every vertex lying between $u$ and $v$ in the sorted radial list $L(z)$ also has distance $\le \lambda/2$ to $z$, so the consecutive path between $u$ and $v$ in $L(z)$ consists solely of edges of key $\le \lambda$---or there is an ultrametric $T_\ell$ with $d_{T_\ell}(u, v) \le \lambda$, in which case subtree contiguity in DFS order connects $u$ and $v$ by consecutive-leaf edges of LCA height $\le \lambda$. Thus $J_A^{\mathrm{sur}}$ preserves every threshold component of $w$ on $A$ exactly. When a physical edge $e \in E(T)$ is temporarily removed from the priority-$0$ union $T \cup J_A^{\mathrm{sur}}$, the unique replacement edge chosen by the dynamic MSF oracle is a minimum-weight edge of $J_A^{\mathrm{sur}}$ crossing the cut $(V_1, V_2)$ of $T \setminus \{e\}$. Since every edge of $J_A^{\mathrm{sur}}$ has weight $\ge w$ and any minimum-$w$ live pair $(u^*, v^*)$ crossing $(V_1, V_2)$ is connected in $J_A^{\mathrm{sur}}$ by a path of weight $\le w(u^*, v^*)$ that must contain at least one crossing edge, the MSF replacement edge has weight \emph{exactly} $\min_{u \in V_1 \cap A,\, v \in V_2 \cap A} w(u, v)$.

For~(3), observe that in~\cite[Section~5]{MBSK26}, the List-of-Lengths path invariant states: for every pair of live terminals $u, v \in A$, every list entry on the unique $u$--$v$ path in $T$ is at most $w(u, v)$. Initially, $T = \MSF(J_{A_0}^{\mathrm{sur}})$ satisfies the bottleneck property of an MST with respect to $w$, so the invariant holds. Under Extension Lock, pruning and suppressing degree-$2$ dead vertices by concatenating lists never creates a new path between live terminals. Under an exact minimum-$w$ live cut replacement of edge $e$ by $(u^*, v^*)$, the only pairs $(x, y) \in A^2$ whose tree path changes are those crossing the cut of $e$, for which $w(x, y) \ge w(u^*, v^*)$ by cut optimality; hence the new singleton entry $w(u^*, v^*)$ preserves the path invariant. Finally, every threshold-counting step in~\cite[Theorems~5.1--5.4]{MBSK26} compares the heavy-entry count against the terminal MST weight $W = w(\MSF(J_A^{\mathrm{sur}}))$ using only Euler's formula and the path invariant, never invoking the triangle inequality on $w$.
\end{proof}

\medskip
\noindent\fbox{\begin{minipage}{\dimexpr\textwidth-2\fboxsep-2\fboxrule\relax}
\textbf{Algorithm 7: Sublinear Worst-Case Bursty \& Single-Update Deletions}
\smallskip
\hrule
\smallskip
\footnotesize
\textbf{Persistent State:} Surrogate list graph $J_A^{\mathrm{sur}}$ (parameters $(C, \beta, U)$, space $\tO(tnU)$), dynamic $\MSF(J_A^{\mathrm{sur}})$, and a separate priority-$0$ union MSF maintaining $T \cup J_A^{\mathrm{sur}}$. Initialize $T \leftarrow \MSF(J_{A_0}^{\mathrm{sur}})$ with singleton edge-length lists. Maintain $T$ in a balanced top-tree storing list lengths, top-two entries with multiplicities, and (for Algorithm~4 / Algorithm~7) exact cumulative token-rank summaries per cluster.
\begin{enumerate}[leftmargin=1.5em]
    \item \textbf{Deletion Burst ($r \le b$ deletions):} For each deleted terminal $v$, remove $v$ from $J_A^{\mathrm{sur}}$ ($\tO(T)$ time), unmark $v$ in $T$, and apply Extension Lock (concatenating lists on degree-$2$ suppression).
    \item \textbf{Surrogate Cut Exchanges (according to regime):}
    \begin{itemize}[leftmargin=1.2em]
        \item \emph{Single burst ($s$ swaps):} Find the $s$ heaviest edges above cutoff $W/(s+1)$ in $T$ and execute $s$ exact surrogate-cut replacements via $T \cup J_A^{\mathrm{sur}}$.
        \item \emph{Repeated bursts ($5s < 9b$ / $5s \ge 9b$ / $2$ swaps per del):} Run~\cite[Algorithms~6, 7, or~5]{MBSK26} using the top-tree score selector and exact minimum-$w$ cut replacements from $T \cup J_A^{\mathrm{sur}}$.
        \item \emph{Penalized deletions (Algorithm~4):} Run~\cite[Algorithm~4]{MBSK26} with internal accuracy $\eps/C$ (or $\eps/2$ for doubling), using exact token-rank truncation to $k-1$ tokens per top-tree merge (storing equal token distances with multiplicities) and exact surrogate-cut replacements from $T \cup J_A^{\mathrm{sur}}$, followed by output correction on a copy.
    \end{itemize}
\end{enumerate}
\end{minipage}}
\medskip

\begin{theorem}[{\bf Sublinear Worst-Case Bursty and Single-Update Deletions}]
\label{thm:bursty-deletions}
For any of the three surrogate-cut indexes $(C, \beta, U)$ with list space $\tO(tnU)$ (unpadded $L$) and per-toggle time $T = tU$, Algorithm~7 achieves the following worst-case burst guarantees (zero spread $D$, adaptive adversary):
\begin{enumerate}[leftmargin=1.5em]
    \item \textbf{Single deletion burst ($s$ swaps):} Ratio $C(1 + b/(s+1))$ in $\tO(rT + st)$ worst-case time.
    \item \textbf{Repeated deletion bursts ($5s < 9b$, $s$ swaps/burst):} Ratio $2C(1 + 4mc)^{1/p}$ ($c = b+2s$, $p = 1 + s/(64c)$) in $\tO(rT)$ worst-case time.
    \item \textbf{Repeated deletion bursts ($5s \ge 9b$, $s$ swaps/burst):} History-independent ratio $8C$ in $\tO(rT)$ worst-case time.
    \item \textbf{Repeated deletions ($2$ swaps/deletion):} Ratio $2C$ in $\tO(rT)$ worst-case time.
    \item \textbf{Penalized deletions (Algorithm~4):} Ratio $\alpha + \eps$ (general), $4+\eps$ ($H$-minor-free/planar), or $2+\eps$ (doubling) using $O(ra)$ strict edits in worst-case burst time $\tO(rA_4)$ (general and doubling, where $A_4 = T + a(t+a)$) or $\tO_{H,\eps}(rt)$ ($H$-minor-free/planar).
\end{enumerate}
\end{theorem}

\begin{proof}
By Lemma~\ref{lem:surrogate-cut}(1)--(3), every List-of-Lengths theorem of~\cite[Section~5]{MBSK26} holds with $W = w(\MSF(J_A^{\mathrm{sur}})) \le C\,\OPT(A)$ in place of $2\,\OPT(A)$, giving the stated ratios immediately: $(1 + b/(s+1))W \le C(1 + b/(s+1))\OPT$ for~(1), $2(1+4mc)^{1/p}W \le 2C(1+4mc)^{1/p}\OPT$ for~(2), $8W \le 8C\,\OPT$ for~(3), and $2W \le 2C\,\OPT$ for~(4). For~(5), running~\cite[Algorithm~4]{MBSK26} with internal accuracy $\eps/C$ yields $(1 + \eps/(2C))W \le (C + \eps/2)\,\OPT$, which gives $\alpha + \eps$ on general graphs and $(1 + \eps/8)(4 + \eps/8) < 4+\eps$ on minor-free graphs (and $(1 + \eps/4)(2 + \eps/4) < 2+\eps$ on doubling graphs with internal accuracy $\eps/2$).

For running time and space, only the $r$ terminal deletions modify $J_A^{\mathrm{sur}}$ (costing $\tO(rT)$ total time). Each swap performs one temporary edge removal and replacement in the priority-$0$ union $T \cup J_A^{\mathrm{sur}}$ ($O(t)$ time) and updates the balanced top-tree. In~(5), each of the $O_k(ra)$ slots and output-correction repairs updates exact truncated token-rank summaries (storing equal token distances with multiplicities so every summary has size linear in its cluster size, giving $\tO(n)$ total top-tree space and $\tO(a)$ merge time per slot), costing $\tO(r(T + a(t+a))) = \tO(rA_4)$ worst-case time (or $\tO_{H,\eps}(rt)$ for fixed $\eps$ on minor-free graphs).
\end{proof}

\subsection{Tightened Bursty Insertions}
\label{sec:bursty-insertions}

Using direct-to-$\OPT$ charging on our surrogate-cut indexes $(C, \beta, U)$ sharpens both delayed and immediate bursty insertions, smoothly interpolating all the way up to dense $(2+\eps)$.

\begin{theorem}[{\bf Sublinear Worst-Case Bursty Insertions}]
\label{thm:bursty-insertions}
For bursty terminal insertions of size $r \le b$ (zero spread $D$, adaptive adversary):
\begin{enumerate}[leftmargin=1.5em]
    \item \textbf{Delayed Bursty Insertions ($s \ge 1$ swaps/burst):} Over any surrogate-cut index $(C, \beta, U)$ in space $\tO(tnU)$, running Delayed Representatives~\cite[Algorithm~3]{MBSK26} with half-score marking maintains competitive ratio
    \[
    Y \;=\; 2C + \beta\bigl(5 + 4\log_3 q + 2H_q\bigr) \;=\; O\bigl(\beta(1 + \log(1 + b/s))\bigr)
    \]
    in $s$ swaps ($\le i + 2s$ strict edits) and $\tO(rT)$ worst-case burst time, where $q = 2b$ ($s=1$) or $q = \lceil b/\lfloor s/2\rfloor\rceil$ ($s \ge 2$).
    \item \textbf{Immediate Bursty Insertions ($\lambda = s/b > 1$):} Over any surrogate-cut index $(C, \beta, U)$ in space $\tO(tnU)$, running discounted MSF swaps with $K = \lambda/(\lambda-1)$ maintains competitive ratio $C\frac{\lambda}{\lambda - 1}$ in $\lceil r\lambda \rceil$ swaps and $\tO(rT + \lceil r\lambda \rceil t)$ worst-case burst time.
    \item \textbf{Dense $(2+\eps)$ Bursty Insertions:} Serializing Algorithm~2 (Theorem~\ref{thm:dense-monotone}) achieves $(2+\eps)$-approximation in $\lceil b(1 + 12/\eps) \rceil$ swaps, $\tO(r F_d)$ worst-case burst time, and strict $O(n^2)$ space.
\end{enumerate}
\end{theorem}

\begin{proof}
For~(2), consider any arrival $v$ and any scale $z = K^j x$. By Lemma~\ref{lem:surrogate-cut}(1) and Theorem~\ref{thm:subsqrt-direct}, whenever two terminals share an optimum-tree vertex at radius $h$, there exists a path in $J_A^{\mathrm{sur}}$ of keys $\le C h$; in particular, the cheapest incident edge $f_v$ of $v$ in $J_A^{\mathrm{sur}}$ bounds its separation from earlier terminals. Thus distinct marked labels at level $z$ are separated at radius $z/(CK)$ (for both old and newly marked labels). Applying Lemma~\ref{lem:cap-lemma} (Cap Lemma) with full marking at $K = \lambda/(\lambda - 1)$ requires suffix credit $G_* = K/(K-1) = \lambda$ swaps per arrival, which is supplied by $\lceil r\lambda \rceil$ swaps per burst. Integrating over $x > 0$ gives $w(T) \le C K\,\OPT(A) = C\frac{\lambda}{\lambda-1}\,\OPT(A)$ in $\tO(rT + \lceil r\lambda \rceil t)$ worst-case time.

For~(1), maintain two surrogate list graphs: $J_{\mathrm{core}}^{\mathrm{sur}}$ on $T_{\mathrm{core}}$ and $J_{\mathrm{all}}^{\mathrm{sur}}$ on all arrived terminals. For the $1$-swap-per-promotion core, set $K = 2$ and mark arrivals at half-score $K^j a_v / 2$: omission costs $G_* a_v / 2 = a_v$ (cancelled by $1$ core swap per promotion), and the direct-to-$\OPT$ separation $z/(2C)$ drops the core cost from $4\beta M$ to $2C M$. Pending arrivals are keyed by their cheapest incident edge $p_v \le \beta \cdot d_G(v, \text{earlier})$ in $J_{\mathrm{all}}^{\mathrm{sur}}$. Scaling the circular-arc radii in~\cite[Lemma~4.3]{MBSK26} to $w_v/(4\beta)$ preserves threefold chronological decay and multiplies the arc-packing bound by $\beta$, giving $4\beta(1 + \log_3 q)M$ for completed blocks, $2\beta H_q M$ for unfinished arrivals, and $\beta M$ for one deferred odd-burst swap. Summing yields $w(T) \le (2C + \beta(5 + 4\log_3 q + 2H_q))\,\OPT(A)$ in $\tO(rT)$ worst-case time. Part~(3) follows immediately from Theorem~\ref{thm:dense-monotone}(1).
\end{proof}

\subsection{Pooled-List Dense Batch Rebuild and Sparse Rebuild}
\label{sec:pooled-rebuild}

When a mixed burst on a dense graph ($m_G = \Theta(n^2)$) is very large ($b \gg n^{1/2+o(1)}$), serializing Algorithm~1 costs $\tO(b\sqrt{n}/\eps) \gg n$. We now show how to rebuild a $(2+\eps)$-approximate Steiner tree from scratch in near-linear time $\tO(r + n^{1+o(1)}\eps^{-2})$ and strict $O(n^2)$ space using only the $O(n^2)$ preprocessed sorted neighbor lists.

\medskip
\noindent\fbox{\begin{minipage}{\dimexpr\textwidth-2\fboxsep-2\fboxrule\relax}
\textbf{Algorithm 8: Pooled-List Dense Batch Rebuild for Large Mixed Bursts}
\smallskip
\hrule
\smallskip
\footnotesize
\textbf{Parameters:} Integer hierarchy height $\ell \ge 1$ (set $\ell = \Theta(\sqrt{\log n})$), $k = 2\ell + 1$, $N = n^{1/k}$, $a = 1/\eps > 1$, prefix sizes $K_i = \lceil a N^i \rceil$ ($1 \le i \le \ell$), landmark upper bounds $p_i = \lceil (2 + \ln n)n / K_i \rceil$.
\begin{enumerate}[leftmargin=1.5em]
    \item \textbf{Preprocessing (strict $O(n^2)$ space):} Using the sorted distance rows, construct the deterministic $k$-level bunch hierarchy~\cite{RTZ05} by successive prefix hitting on restricted orders (shrinking each level by factor $N$ using $O(N\log n)$ prefixes), and greedily compute hitting sets $P_i$ of size $\le p_i$ for every $K_i$-nearest prefix ($1 \le i \le \ell$).
    \item \textbf{Fallback Check:} If $|A| \le 1$, return the empty tree. If $N a^2 \ge n$ or workspace exceeds $O(n^2)$, run dense Prim's algorithm on $A$ directly in $O(|A|^2)$ time.
    \item \textbf{Hierarchical Shrinking Representatives:} Compute the static $k$-level radial MST $T_0$ on $A$ (Theorem~\ref{thm:subsqrt-direct}) of weight $V \le (4k-2)\,\OPT(A)$. Set
    \[
    \tau_i = \frac{\eps V}{16 k \ell p_i}, \qquad e_i = \frac{\eps \tau_i}{32} \quad (1 \le i \le \ell), \qquad (\tau_0, e_0) = (0, 0), \qquad \tau_{\ell+1} = \infty.
    \]
    Set $S_0 = A$. For each $i = 1, \dots, \ell$, partition first visits on the doubled Euler tour of $T_0$ into intervals of length $e_i$ and choose one representative per interval to form $S_i$ ($|S_i| \le 1 + 2V/e_i$).
    \item \textbf{Pooled-by-Center List Construction:} For each $i = 0, \dots, \ell-1$, insert every $u \in S_i$ into the level-$(i+1)$ strict-ball lists ($z$ in $u$'s strict $P_{i+1}$-ball) and single nearest-pivot list ($z = p_{i+1}(u) \in P_{i+1}$). \textbf{Pool all levels $1, \dots, \ell$ by center $z \in V$}: sort the distinct members inserted at center $z$ by nondecreasing distance $d_G(\cdot, z)$ and connect consecutive members $(u, v)$ with key $2\max\{d_G(u, z), d_G(v, z)\}$.
    \item \textbf{Final MST:} Form the union of $T_0$, all pooled-list edges, and the exact pairwise clique on the top set $S_\ell$, and return an MST of this union.
\end{enumerate}
\end{minipage}}
\medskip

\begin{theorem}[{\bf Pooled-List Dense Batch Rebuild and Sparse Rebuild}]
\label{thm:pooled-rebuild}
For any mixed burst of size $r \le b$ (with recourse $\le 2(n-1)$ strict edits and zero spread $D$):
\begin{enumerate}[leftmargin=1.5em]
    \item \textbf{Dense Graphs ($m_G = \Theta(n^2)$):} Algorithm~8 uses strict $O(n^2)$ space and outputs a $(2+\eps)$-approximate Steiner tree in $\tO(r + \poly(\ell) n N a^2)$ worst-case time---which at $\ell = \Theta(\sqrt{\log n})$ yields $\tO(r + n^{1+o(1)}\eps^{-2})$ time, beating serialized updates whenever $b \gg n^{1/2+o(1)}$.
    \item \textbf{Sparse Graphs ($m_G = \tO(n)$):} Running Mehlhorn's $2$-approximate Voronoi Steiner tree algorithm on $G$ and $A$ outputs a $2$-approximate Steiner tree in $O(r + m_G + n\log n)$ time and $O(m_G + n)$ space.
\end{enumerate}
\end{theorem}

\begin{proof}
Part~(2) is immediate from Mehlhorn's algorithm~\cite{KMB81}. For~(1), let $O$ be an optimal Steiner tree on $A$ of weight $M = \OPT(A)$. Every terminal $v \in A$ reaches its level-$i$ representative $\hat{v}_i \in S_i$ in $T_0$ along edges of bottleneck weight $\le e_i$. Fix any threshold $x \in [\tau_i, \tau_{i+1})$ ($0 \le i \le \ell$) and set $h = x / [2(1 + \eps/4)]$. If $i < \ell$, discard every connected component of the output graph at threshold $x$ that contains a representative in $S_i$ within distance $h + e_i$ of its assigned level-$(i+1)$ pivot; by prefix connectivity in each pivot's pooled list, at most $p_{i+1}$ components are discarded (and $0$ at the top clique $i = \ell$). Before the clique, any remaining terminal $v \in A$ covering an optimum vertex $z \in V(O)$ within tree distance $h$ has its representative $\hat{v}_i \in S_i$ at distance $d_G(\hat{v}_i, z) \le h + e_i < x/2$ from $z$ (since $e_i \le \eps x / 32$), so $z$ lies strictly inside $\hat{v}_i$'s level-$(i+1)$ strict ball and $\hat{v}_i$ was inserted into $z$'s pooled list.

Crucially, because all levels $1, \dots, \ell$ are \emph{pooled by center $z$}, define $c_z(x)$ to be the minimum optimum-tree distance from $z$ to any terminal whose representative \emph{at any level $j \le i$} entered $z$'s pooled list (admitting all terminals at the clique $i = \ell$). As $x$ increases across thresholds $\tau_1, \dots, \tau_\ell$, the eligible set only grows, so $c_z(x)$ is \emph{monotone nonincreasing} in $x$. Moreover, any minimizer achieving $c_z(x) \le h$ at level $j \le i$ has displacement $e_j \le e_i$, so its representative also lies within $h + e_i < x/2$ of $z$ and connects to the covering component via the pooled prefix of $z$ (or via the clique when $i = \ell$). Thus every non-root remaining component has a shallowest covered vertex $z \in V(O)$ satisfying $c_z(x) \le h < c_z(x) + w_z$ (where $w_z$ is $z$'s parent edge length in $O$). Integrating over $x \in (0, \infty)$ gives
\[
w(R) \;\le\; 2\Bigl(1 + \frac{\eps}{4}\Bigr) M + \sum_{i=1}^\ell p_i \tau_i \;=\; 2\Bigl(1 + \frac{\eps}{4}\Bigr) M + \frac{\eps V}{16 k} \;<\; \Bigl(2 + \frac{\eps}{2} + \frac{\eps}{4}\Bigr) M \;<\; (2+\eps)M,
\]
using $V \le (4k-2)M < 4k M$.

For running time, constructing $T_0$ takes $\tO(k n N)$ time; inserting $S_0 = A$ into level-$1$ lists takes $\tO(n K_1)$ time; for each $1 \le i < \ell$, $|S_i| \le 1 + 2V/e_i = O(k\ell a^2 p_i)$, so inserting $S_i$ into level-$(i+1)$ lists takes $\tO(k\ell a^2 p_i K_{i+1})$ time; and building the top clique on $S_\ell$ takes $O(|S_\ell|^2) = O((k\ell a^2 p_\ell)^2)$ time. Since $p_i K_{i+1} = \tO(n N)$ and $p_\ell^2 = \tO((n / (a N^\ell))^2) = \tO(n N / a^2)$ (as $k = 2\ell + 1$ implies $n^2 / N^{2\ell} = n N$), total work beyond reading the $r$ burst updates is
\[
\tO\Bigl(knN + nK_1 + k\ell a^2 \sum_{i=1}^{\ell-1} p_i K_{i+1} + (k\ell a^2 p_\ell)^2\Bigr) \;=\; \tO\bigl(\poly(\ell)\, n N a^2\bigr).
\]
Setting $\ell = \Theta(\sqrt{\log n})$ yields $N = n^{1/(2\ell+1)} = n^{o(1)}$ and rebuild time $\tO(r + n^{1+o(1)}a^2)$ in strict $O(n^2)$ space.
\end{proof}

\subsection{Mixed Bursts: Strict-Edit Impossibility and Free Pruning}
\label{sec:mixed-bursts}

While serializing Algorithm~1 (dense, sparse, or minor-free) or Extension Lock handles strict mixed bursts with $O(rJ)$ or $O(rj)$ edits per burst (Table~\ref{tab:bursty-master}), one may ask whether sub-unit strict metric-edge recourse ($s \le b$ edits per burst) can maintain any bounded competitive ratio under mixed bursts. We prove this is unconditionally impossible---even if the algorithm may retain arbitrary deleted vertices as Steiner nodes.

\begin{theorem}[{\bf Unconditional Strict-Edit Lower Bound for Mixed Bursts ($s \le b$)}]
\label{thm:mixed-strict-lb}
For mixed bursts of size $\le b$, no algorithm limited to $s \le b$ strict metric-edge edits per burst can achieve any bounded competitive ratio (even when allowed to retain arbitrary deleted vertices as Steiner vertices and when insertion attachments are free).
\end{theorem}

\begin{proof}
\emph{Case $s < b$:} Place a unit-distance pair $\{u, v\}$ and $b$ remote terminals at pairwise and external distance $R \gg 1$. Start with all $b+2$ vertices live, then delete all $b$ remote terminals in one burst. To achieve competitive ratio $< R$, all $b$ remote edges of cost $R$ must be removed (even if remote vertices are retained as Steiner nodes, they cannot lower cost below $R$ if any edge to them remains). Since $s < b$, at least one edge of cost $R$ survives, forcing ratio $\ge R \to \infty$.

\emph{Case $s = b$:} Consider a universe of $2b + 1$ vertices, initially all live, and execute two consecutive full deletion bursts of size $b$ each, ending at a single surviving terminal. Let $k_{\mathrm{add}}$ be the number of new edges added during Burst~1 that must later be deleted during Burst~2. Since the initial tree has $2b$ edges and the final singleton has $0$ edges, the total number of strict edge edits across both bursts is at least $2b + 2k_{\mathrm{add}}$, whereas the total budget is $2s = 2b$. Hence $k_{\mathrm{add}} = 0$: the algorithm cannot add \emph{any} edge during Burst~1. Now let the adversary choose Burst~1 to delete an internal vertex $v$ of the initial tree while keeping at least two neighbors of $v$ live (always possible for $b \ge 1$ in any tree on $2b+1 \ge 3$ vertices). Because no edges may be added, connecting those two live neighbors forces retaining $v$ as a Steiner vertex, which leaves at least $b + 1$ edges in the tree after Burst~1 (at least $b$ edges incident to the $b+1$ surviving terminals plus connectivity through $v$). Removing all remaining edges in Burst~2 requires at least $b+1$ deletions, exceeding the budget $s = b$ and forcing unbounded ratio.
\end{proof}

Because strict recourse $s \le b$ is unconditionally infeasible for mixed bursts, we next analyze the natural relaxation of \emph{free dead-subtree pruning} (discarding maximal terminal-free hanging subtrees without charging for their edges). Under free pruning, spread-independent competitive ratios become achievable even with $0$ swaps.

\begin{theorem}[{\bf Mixed Bursts Under Free Dead-Subtree Pruning}]
\label{thm:free-pruning}
For mixed bursts of size $r \le b$ over $m$ bursts under free dead-subtree pruning (zero spread $D$, adaptive adversary):
\begin{enumerate}[leftmargin=1.5em]
    \item \textbf{Zero Swaps ($0$ swaps/burst):} Maintaining ambient-MST geometric threshold clusters achieves competitive ratio $O(n\log n)$ in $\tO(r\sqrt{n})$ worst-case burst time (and $(n-1)^2$ in $\tO(r)$ time if free degree-$2$ suppression is also allowed).
    \item \textbf{Positive Swaps ($1 \le s < b$ swaps/burst):} Contracted-Kruskal attachments with $\lfloor s/2\rfloor$ greedy ancestor marks achieve spread-independent competitive ratio $m b H_m$, where $H_m = (4\lceil 2b/s\rceil + 2)^m$, in $\tO(r + n^2)$ worst-case burst time.
\end{enumerate}
\end{theorem}

\begin{proof}
\emph{Part~(1) ($0$ swaps):} Precompute an ambient MST $T_{\mathrm{amb}}$ of $G$ and build a laminar hierarchy of geometric threshold clusters: scanning edges of $T_{\mathrm{amb}}$ in sorted order, whenever the next uncovered edge has weight $y$, form a cluster level at threshold $2y$ (so cluster thresholds grow geometrically by factors $\ge 2$). On each terminal insertion, locate the smallest currently occupied ancestor cluster in the hierarchy and attach the newcomer to the nearest currently present vertex in $T_{\mathrm{amb}}$-distance within that cluster; on deletions, apply free dead-subtree pruning.

Let $M = \OPT(A)$ at the end of any burst. The final live set $A$ lies inside a single threshold cluster $C^*$ of threshold $R \le 2M$. By the cluster attachment rule, every edge surviving in $R$ was born inside $C^*$, hence at some cluster level $y \le R$. Fix any level-$y$ cluster $C \subseteq C^*$ of ambient MST weight $W'$, and consider all surviving edges born in $C$ of ambient length $\ge z$: because earlier surviving endpoints in $C$ were already present when later ones attached, the newly attached endpoints of these edges are pairwise $z$-separated in $T_{\mathrm{amb}}$-distance. Doubling $C$ into a tour of length $2W'$ shows that the $j$-th longest surviving edge born in $C$ has length at most $2W'/j$, so harmonic summation bounds the total weight of surviving edges born in $C$ by $O(W' \log n)$. Across all clusters at level $y$, cluster weights sum to at most $n y$. Summing geometrically over all levels $y \le R \le 2M$ yields total surviving tree weight $O(n R \log n) = O(n \log n) \cdot M$. Using balanced chunks of size $\Theta(\sqrt{n})$ on the Euler tour of $T_{\mathrm{amb}}$ with centroid-ancestor distance minima indexed by cluster DFS rank per chunk implements each burst in $\tO(r\sqrt{n})$ worst-case time. (With free degree-$2$ suppression, maintaining a simple ambient-MST shortcut tree gives ratio $(n-1)^2$ in $\tO(r)$ time.)

\emph{Part~(2) ($1 \le s < b$ swaps):} We maintain the invariant that for every pair of present vertices $(u, v)$, the maximum edge weight on the unique $u$--$v$ path in $T$ (its \emph{bottleneck}) is at most $B \cdot d_G(u, v)$, initially $B = 1$. On each burst:
\begin{enumerate}[label=(\alph*),leftmargin=1.5em]
    \item Unmark all departing terminals and apply free dead-subtree pruning.
    \item Attach all newly arriving terminals by running Kruskal's algorithm with the existing tree $T$ contracted into a single supernode (taking an ordinary MST if $T$ is empty), recording one root per old vertex of $T$ that receives new subtrees.
    \item Set $q' = \lceil 2b/s \rceil$. Greedily mark at most $\lfloor s/2 \rfloor$ newly attached vertices so that every new vertex reaches a marked vertex or an old root within $q'$ parent steps: repeatedly pick a deepest uncovered new vertex and mark its ancestor $q'$ steps above it. Each mark charges a disjoint descending path of $q'$ new vertices (since later paths start no deeper and cannot cross an existing mark), so at most $\lfloor b/q'\rfloor \le \lfloor s/2 \rfloor$ vertices are marked.
    \item Scan all pairs of present vertices $(u, v)$ in nondecreasing order of distance $h = d_G(u, v)$. Whenever the current tree bottleneck between $u$ and $v$ exceeds $(4q' + 2) B h$, replace a maximum-weight edge on the $u$--$v$ path by $(u, v)$ (updating a dynamic tree in $O(\log n)$ time). Finally, multiply $B$ by $4q' + 2$ and prune again.
\end{enumerate}
We verify that Step~(d) executes at most $s$ swaps. Bottlenecks never increase during Step~(d). Any violating pair $(u, v)$ at distance $h$ must belong to distinct contracted-Kruskal root subtrees (otherwise the contracted-Kruskal tree already connects them by edges $\le h$), and every attachment edge on the path from $u$ or $v$ up to its root has weight $\le h$ by contracted-Kruskal optimality. Associate each of $u, v$ to the first marked vertex or old root encountered walking up toward its root (within $\le q'$ steps of length $\le h$). Both cannot associate to old roots, since then those two roots would lie within distance $(2q' + 1)h$, so by the previous burst's invariant they would already be connected in $T$ at bottleneck $\le (2q'+1)Bh < (4q'+2)Bh$. Thus every swap is either \emph{mark-to-mark} or \emph{mark-to-root}:
\begin{itemize}[leftmargin=1.5em]
    \item Each mark-to-mark swap merges two previously disconnected mark classes at threshold $(4q'+2)Bh$, which remain connected as $h$ increases; hence at most $\lfloor s/2 \rfloor - 1$ mark-to-mark swaps occur.
    \item Each mark participates in at most one mark-to-root swap: if a single mark $z$ triggered two mark-to-root swaps to old roots $r_1, r_2$ at scales $h_1 \le h_2$, then $d_G(r_1, r_2) \le d_G(r_1, z) + d_G(z, r_2) \le (2q'+1)h_1 + (2q'+1)h_2 \le (4q'+2)h_2$, so $r_1$ and $r_2$ were already connected in $T$ at bottleneck $\le (4q'+2)B h_2$, contradicting the second violation.
\end{itemize}
Hence at most $\lfloor s/2 \rfloor + \lfloor s/2 \rfloor \le s$ swaps suffice. After $m$ bursts, $B = (4q'+2)^m = H_m$. Since every surviving edge separates two live terminals at distance $\le M$ (by free pruning), every surviving edge has weight $\le H_m M$, and at most $mb$ vertices have appeared in total, giving $w(T) \le m b H_m M$ in $\tO(r + n^2)$ time per burst.
\end{proof}

\section{Conditional and Structural Barriers}
\label{sec:barriers}

To explain why our update-time exponents, deterministic $n^{o(1)}$ factors, and approximation constants cannot be trivially pushed further within current dynamic-graph machinery, we establish three groups of formal barriers: conditional update-time lower bounds under OMv (Section~\ref{sec:bar-omv}), a deterministic dynamic-connectivity reduction for per-list-edit MSF maintenance (Section~\ref{sec:bar-conn}), and exact sharpness constructions for our radial-list, portal-cover, and bursty bounds (Section~\ref{sec:bar-sharp}).

\subsection{OMv Representative-Certificate and Exact-Cost Barriers}
\label{sec:bar-omv}

Recall the Online Matrix-Vector Multiplication (OMv) conjecture of Henzinger, Krinninger, Nanongkai, and Saranurak~\cite{HKNS15}: given an $q \times q$ Boolean matrix $M$ preprocessed in $\poly(q)$ time, answering $q$ online vector queries $v^{(1)}, \dots, v^{(q)} \in \{0, 1\}^q$ by outputting $M v^{(j)}$ before receiving $v^{(j+1)}$ requires $q^{3 - o(1)}$ total time.

\begin{theorem}[{\bf OMv Representative-Certificate and Exact-Cost Barriers}]
\label{thm:bar-omv}
Assume the OMv conjecture~\cite{HKNS15}.
\begin{enumerate}[leftmargin=1.5em]
    \item \textbf{Representative-Certificate Barrier (Stretch $< 3$):} No dynamic algorithm on $n$-vertex weighted graphs with polynomial preprocessing can maintain an explicit sparse representative certificate $H$ (with noncontracting terminal edges and explicit edge updates) preserving all live-pair bottleneck distances within any fixed multiplicative factor strictly below $3$ in $O(n^{1/2 - c})$ worst-case or amortized update time (for any constant $c > 0$). The same barrier applies to auxiliary graphs preserving threshold components below $3$.
    \item \textbf{Exact Steiner Cost Barrier:} Maintaining the exact optimal Steiner tree cost $\OPT(A)$ under single terminal insertions and deletions requires $\Omega(n^{1/2 - o(1)})$ update time.
    \item \textbf{Non-Bundle Obstruction for $> 2$-Gap OMv Encodings:} No polynomial-size static encoding $L(U) \cup R(V)$ of row/column subsets can produce a uniform cheap-YES gap strictly above $2$ across all Boolean matrices.
\end{enumerate}
\end{theorem}

\begin{proof}
\emph{Part~(1):} Given a $q \times q$ Boolean matrix $M$ with $q = \Theta(n^{2/3})$, construct a bipartite metric core with $q$ row vertices $R_{\mathrm{row}}$ and $q$ column vertices $C_{\mathrm{col}}$: place an edge of weight $1$ between row $i$ and column $j$ whenever $M_{ij} = 1$, and assign distance $3$ to all other core pairs (the shortest-path metric on this bipartite graph gives distance $1$ to matrix-$1$ pairs and distance $3$ to every missing row--column pair by bipartiteness). Pad the graph with distant disjoint clusters of size $K = \lceil n^{1/3} \rceil$ so that the total vertex count is $n$ and any hitting set of $K$-balls has size $p = \Omega(n/K) = \Omega(n^{2/3})$.

For each online vector $v \in \{0, 1\}^q$, activate all column vertices $\{j \in C_{\mathrm{col}} : v_j = 1\}$, then probe each row $i \in R_{\mathrm{row}}$ one at a time by inserting $i$, testing whether $i$ has an incident certificate edge of weight strictly below $3$ (maintaining incidence counts in $O(1)$ time per explicit edge change), and deleting $i$. Because every distinct core pair has distance at least $1$ and the snapshot MST on at most $q$ active vertices has weight $O(q)$ (with $q / n^{2/3}$ chosen sufficiently small so the representative grouping radius satisfies $a < 1$), every active core vertex represents itself. Because the certificate preserves all live-pair bottlenecks within a factor strictly below $3$, row $i$ has an incident edge of weight $< 3$ (or, for auxiliary threshold-component graphs, lies in the same $< 3$-component as a supervertex linked to active columns) if and only if $(M v)_i = 1$. Processing all $q$ vectors performs $O(q^2)$ terminal toggles; an $O(n^{1/2 - c})$ update time would solve OMv in $O(q^2 \cdot (q^{3/2})^{1/2 - c}) = O(q^{2.75 - 1.5c})$ total time, refuting OMv.

\emph{Part~(2):} Follows from the standard OMv reduction~\cite{HKNS15} on a $\sqrt{n} \times \sqrt{n}$ bipartite graph with unit edges for $M_{ij} = 1$ and distance $2$ otherwise, where activating $u \subseteq R_{\mathrm{row}}$ and $v \subseteq C_{\mathrm{col}}$ plus a hub at distance $1$ from $R_{\mathrm{row}}$ and $1$ from $C_{\mathrm{col}}$ distinguishes $u^\top M v = 1$ from $0$ by an exact additive cost gap of $1$ in $\OPT(A)$ across $O(q^2)$ toggles with $q = \Theta(\sqrt{n})$.

\emph{Part~(3):} Consider the $N \times N$ identity matrix, where diagonal pairs $(U, \bar{U})$ over middle-sized subsets are NO instances and all off-diagonal pairs are YES instances with YES cost bound $B$. If two distinct left encodings $L(U_1)$ and $L(U_2)$ intersect (or if any encoding is empty), the union of the two crossed YES trees spans a diagonal NO pair at cost at most $2B$. Thus any encoding achieving a gap strictly above $2$ requires exponentially many pairwise-disjoint vertex sets.
\end{proof}

\subsection{Deterministic $n^{o(1)}$ Dynamic-Connectivity Barrier}
\label{sec:bar-conn}

In our modular framework (Section~\ref{sec:msf-interface}), instantiating the dynamic MSF oracle with~\cite{CGLNPS20,NSW17} introduces a strictly deterministic $n^{o(1)}$ factor. The following reduction shows that eliminating this $n^{o(1)}$ factor deterministically on a per-list-edit basis for the radial list graph $J_A$ is at least as hard as achieving deterministic $\polylog$ worst-case dynamic connectivity on general graphs.

\begin{theorem}[{\bf Deterministic Per-List-Edit MSF Barrier}]
\label{thm:bar-conn}
Suppose there is a strictly deterministic algorithm that, on any fixed $n$-vertex weighted graph $G = (V, E, w)$ with polynomial preprocessing, maintains the exact minimum spanning forest $\MSF(J_A)$ of the radial list graph $J_A$ in $\polylog(n)$ worst-case time per list edit. Then there exists a strictly deterministic dynamic connectivity (and fixed-weight MSF) algorithm on arbitrary $q$-vertex graphs with $\polylog(q)$ worst-case update time.
\end{theorem}

\begin{proof}
Given an arbitrary $q$-vertex dynamic graph $G_{\mathrm{dyn}} = (U, F)$ starting empty, construct a fixed complete weighted graph $G = (V, E, w)$ on $n = \Theta(q^2)$ vertices as follows: create one \emph{port} vertex for each $u \in U$, one \emph{switch} vertex $s_{uv}$ and one \emph{witness} vertex $w_{uv}$ for every unordered pair $\{u, v\} \in \binom{U}{2}$, and a single global landmark $p$. Assign all edge weights in $[1, 2]$ (automatically satisfying the triangle inequality so $d_G = w$) so that $p$ is the unique singleton landmark hitting every vertex's $8$-nearest-neighbor ball $N_8(v)$, while for every pair $\{u, v\}$, the local radial lists around $s_{uv}$ and $w_{uv}$ place $u$ and $v$ adjacent at key $1$ precisely when $s_{uv}$ is active (encoding edge $\{u, v\} \in F$), and separate them by key $2$ when $s_{uv}$ is inactive.

Toggling an edge $\{u, v\}$ in $G_{\mathrm{dyn}}$ translates to toggling the single switch vertex $s_{uv}$ in $A$, which produces $O(1)$ elementary list edits in $J_A$. Two vertices $u, v \in U$ are connected in $G_{\mathrm{dyn}}$ if and only if the unique path between their port vertices in $\MSF(J_A)$ has maximum edge weight strictly below $2$ (queried in $O(\log n)$ time via $\texttt{PathMax}(u, v)$). Hence a deterministic $\polylog(n) = \polylog(q)$ worst-case per-list-edit exact MSF algorithm for $J_A$ immediately yields deterministic $\polylog(q)$ worst-case dynamic connectivity on $G_{\mathrm{dyn}}$.
\end{proof}

\subsection{Exact Sharpness Constants and Structural Obstructions}
\label{sec:bar-sharp}

We collect four exact tightness constructions confirming that the approximation constants and burst dependencies in Sections~\ref{sec:sparse}--\ref{sec:bursty} are sharp.

\begin{theorem}[{\bf Sharpness of Radial-List, Portal-Cover, and Bursty Constants}]
\label{thm:bar-sharp}
The following lower bounds hold unconditionally:
\begin{enumerate}[leftmargin=1.5em]
    \item \textbf{Radial-List Factor $4k-2$ (Theorem~\ref{thm:subsqrt-direct}):} For every fixed integer $k \ge 2$, the direct-to-$\OPT$ ratio $4k-2$ of $k$-level radial lists is exact for via-center keys $q_z(u, v) = 2\max\{d_G(u, z), d_G(v, z)\}$ (reaching $(4k-2)(r-1)/r \to 4k-2$), and reaches at least $4k-3-o(1)$ even if exact metric distances $d_G(u, v)$ are used as keys.
    \item \textbf{Bipartite Portal Leaf-Pruning $4+2\rho$ (Theorem~\ref{thm:portal-bipartite}):} For every $\rho \ge 0$, naive leaf-pruning on $\MSF(H_{\mathrm{bip}})$ with a $(1+\rho)$-stretch portal cover of degree $P = O(\log n)$ has worst-case ratio at least $4 + 2\rho - o(1)$.
    \item \textbf{Single Deletion Burst from MST Initialization (Theorem~\ref{thm:bursty-deletions}(1)):} Starting from the unique terminal MST, any algorithm executing at most $s$ swaps on a single deletion burst of size $b$ has competitive ratio $\Omega(1 + b/(s+1))$.
    \item \textbf{Zero-Swap Free-Pruning Barriers (Theorem~\ref{thm:free-pruning}(1)):} For mixed bursts with $0$ swaps and free dead-subtree pruning (without degree-$2$ suppression), every deterministic algorithm has competitive ratio $\Omega(n)$ on the unit cycle, while pure nearest-neighbor greedy suffers $\Omega(2^n)$.
\end{enumerate}
\end{theorem}

\begin{proof}
\emph{Part~(1) (Radial-list sharpness):} For via-center keys $q_z$, take a unit star with $r$ live leaves ($\OPT = r$). Give each leaf a private pendant pivot at distance $2i-1$ of highest level $i$ for each $1 \le i < k$, and pad with remote dummy leaves at one top pivot to reach $\lfloor n^{1-i/k}\rfloor$ vertices at each intermediate level $i < k-1$ so every required prefix hits a top pivot before any non-self dummy. By strict exclusion at equality, lower lists never join distinct leaves, and every top-level list has radii $2k-3, 2k-1, \dots, 2k-1$, yielding via-center MSF weight $(4k-2)(r-1)$ and ratio $(4k-2)(r-1)/r \to 4k-2$.

For exact metric keys $d_G(u, v)$, take two banks of $r$ unit stars each (even $r$), with leaves $(a, i)$ indexed modulo $r$, keeping the private pivots. Match each leaf $(a, i)$ to $(a + r/2, i)$ in its own bank, and designate as foreign neighbors all leaves of opposite-bank star $a + i$ (for a left leaf) or $a - i$ (for a right leaf) excluding index $i$. At each top pivot, order its list as: owner, mate, alternating remaining home leaves and foreign neighbors (with direct lengths in $(2k-1-\xi, 2k-1)$ for $\xi \downarrow 0$), followed by a Dirac Hamilton cycle of the remaining vertices forbidding same-star, matched, and foreign adjacencies (with direct lengths in $(2k+1-3\xi, 2k+1-2\xi)$). Cross-star distances outside matched and foreign pairs are at least $4k-2-3\xi$, only the $\le r^2$ matching edges can be cheaper ($\ge 4k-4-\xi$), and the $2r^2$ unit spokes connect via foreign pairs for $O(kr)$ extra cost, driving the exact-key ratio to at least $4k-3-o(1)$ as $r \to \infty$ and $\xi \downarrow 0$.

\emph{Part~(2) (Bipartite portal sharpness):} Take $r$ live leaves of a unit star ($\OPT \le r$). Give each leaf a pendant portal at distance $\rho$ shared by all leaves (identifying pendants with leaves when $\rho = 0$), and give each consecutive pair of leaves a private portal with both spokes of length $2 + \rho - \xi$ ($0 < \xi < 1$). Let nonterminals see all core portals and pad with $2^r$ inactive center leaves seeing all core portals to keep $P = O(\log n)$. Pendant paths certify stretch $1+\rho$. After minimum spokes are contracted, Kruskal's algorithm buys the entire private chain of length $2(r-1)(2+\rho-\xi)$ before any distant pendant spoke, giving pruned ratio $2(r-1)(2+\rho-\xi)/r \to 4 + 2\rho$ as $r \to \infty$ and $\xi \downarrow 0$.

\emph{Part~(3) (Tripod single-burst sharpness):} Glue $4(s+1)$ copies of a three-arm unit tree (each arm of length $L = \Theta(b/(s+1))$) at a common tip, adding length-$3/2$ edges forming a triangle among the three tips of each copy. The unit arm edges form the unique initial MST. Delete all non-tip vertices in a single burst of size $\le b$. At most $2s$ copies meet any endpoint of the $s$ added edges; the remaining $\ge 2(s+1)$ untouched tripods each retain full arm cost $\Omega(L)$ even after degree-$2$ suppression, against $O(1)$ optimal cost per copy, forcing ratio $\Omega(L) = \Omega(b/(s+1))$.

\emph{Part~(4) (Free-pruning barriers):} On the $n$-vertex unit cycle with all vertices initially live, expand each edge of the maintained tree along a fixed shortest arc. Routing a full clockwise circuit of length $n$ through the tree cancels to zero net signed displacement, so some adjacent cycle pair $(u, v)$ must route around the tree with signed displacement $\le 1 - n$ (path length $\ge n - 1$). Deleting all $n - 2$ other vertices leaves only $\{u, v\}$ with $\OPT = 1$, forcing ratio $\Omega(n)$ without suppression. For pure nearest-neighbor greedy, inserting $0, 1, c, c^2, \dots, c^{n-2}$ on the real line with $c = 1/2 + 1/n$ attaches each $c^j$ to $c^{j-1}$; deleting all points except $0$ and $c^{n-2}$ leaves a path of length $\ge 1$ against $\OPT = c^{n-2}$, forcing ratio $\Omega(2^n)$.
\end{proof}

\section{Concluding Remarks and Open Problems}
\label{sec:conclusion}

We have presented a unified, spread-independent, adaptive-adversary framework for dynamic Steiner trees on weighted graphs that simultaneously achieves sublinear worst-case update time, subquadratic or near-linear space, and constant worst-case edge recourse across dense, sparse, sub-$\sqrt{n}$ general, planar/$H$-minor-free, doubling, and bursty update regimes. Modularizing dynamic MSF maintenance cleanly separates our Steiner-tree certificates from dynamic connectivity advances, strictly improving Giliberti, Hajiaghayi, Mahdavi, and Yang~\cite{GHMY26} and {\L}\k{a}cki, O\'cwieja, Pilipczuk, Sankowski, and Zych~\cite{LOP15} across every baseline.

Five concrete open problems remain:
\begin{enumerate}[leftmargin=1.5em]
    \item \textbf{History-Independent Positive-Swap Free Pruning:} In Theorem~\ref{thm:free-pruning}(2), our $1 \le s < b$ free-pruning mixed-burst guarantee grows exponentially in the burst count $m$. Can one achieve a spread-independent, history-independent ratio depending only on $b/s$ (or $n$)?
    \item \textbf{Additive Mixed-Burst Strict Recourse:} For strict $(2+\eps)$ mixed bursts of size $r \le b$, serializing Algorithm~1 incurs $O(r \eps^{-2}\ln(2/\eps))$ edits per burst. Can this be improved to an additive bound $O(r + \eps^{-2}\ln(2/\eps))$?
    \item \textbf{Breaking $\sqrt{n}$ on General Graphs Beyond Explicit Certificates:} Theorem~\ref{thm:bar-omv}(1) rules out $O(n^{1/2-c})$ update time for any explicit $< 3$-stretch representative certificate under OMv, but does not rule out sub-$\sqrt{n}$ update time for maintaining a $(2+\eps)$-approximate Steiner tree (or merely its cost) without explicit $<3$-stretch certificates. Resolving whether $(2+\eps)$ on general graphs requires $\Omega(n^{1/2 - o(1)})$ time remains open.
    \item \textbf{Planar $(2+\eps)$ with Both $n^{1/3}$ Time and Constant Recourse:} On planar and $H$-minor-free graphs, Theorem~\ref{thm:minorfree-n13} breaks $\sqrt{n}$ to $\tO_{H,\eps}(t n^{1/3})$ worst-case time with $\tO_{H,\eps}(n^{1/3})$ recourse, whereas Theorem~\ref{thm:minorfree-constrec} achieves $O(\eps^{-2}\ln(2/\eps))$ worst-case recourse in $\tO_{H,\eps}(t\sqrt{n})$ time. Can one achieve $(2+\eps)$, $o(\sqrt{n})$ worst-case time, near-linear space, and $O_\eps(1)$ worst-case recourse simultaneously?
    \item \textbf{Deterministic $\polylog(n)$ Worst-Case Update Time:} By Theorem~\ref{thm:bar-conn}, eliminating $n^{o(1)}$ deterministically via per-list-edit MSF maintenance is as hard as deterministic $\polylog$ worst-case dynamic connectivity. Can a batched Steiner-tree certificate bypass general dynamic connectivity?
\end{enumerate}

\vspace{2mm}
\noindent\textbf{AI Statement.}  Algorithmic ideas, data-structure reductions, and proofs in this manuscript were developed interactively with Gemini (Google). The authors verified all mathematical arguments and take full responsibility for the contents.

\end{document}